\documentclass[twoside,twocolumn,9pt]{article}
\usepackage{extsizes}
\usepackage[super,sort&compress,comma]{natbib}
\usepackage[version=3]{mhchem}
\usepackage[left=1.5cm, right=1.5cm, top=1.785cm, bottom=2.0cm]{geometry}
\usepackage{balance}
\usepackage{mathptmx}
\usepackage{sectsty}
\usepackage{graphicx}
\usepackage{lastpage}
\usepackage[format=plain,justification=justified,singlelinecheck=false,font={stretch=1.125,small,sf},labelfont=bf,labelsep=space]{caption}
\usepackage{float}
\usepackage{fancyhdr}
\usepackage{fnpos}
\usepackage[english]{babel}
\addto{\captionsenglish}{%
  
}
\usepackage{array}
\usepackage{helvet}        % arXiv: portable sans (was droidsans)
\usepackage{charter}
\usepackage[T1]{fontenc}
\usepackage[usenames,dvipsnames]{xcolor}
\usepackage{setspace}
\usepackage[compact]{titlesec}
\usepackage{hyperref}
\usepackage{epstopdf}%This line makes .eps figures into .pdf - please comment out if not required.

\usepackage{amsmath}      % \text{}, \tfrac, \big in equations
\usepackage{multirow}     % required by the appended SI tables
\usepackage[utf8]{inputenc}

\definecolor{cream}{RGB}{222,217,201}

\begin{document}

\pagestyle{fancy}
\thispagestyle{plain}
\fancypagestyle{plain}{
%%%HEADER%%%
\renewcommand{\headrulewidth}{0pt}
}
%%%END OF HEADER%%%

%%%PAGE SETUP - Please do not change any commands within this section%%%
\makeFNbottom
\makeatletter
\renewcommand\LARGE{\@setfontsize\LARGE{15pt}{17}}
\renewcommand\Large{\@setfontsize\Large{12pt}{14}}
\renewcommand\large{\@setfontsize\large{10pt}{12}}
\renewcommand\footnotesize{\@setfontsize\footnotesize{7pt}{10}}
\makeatother

\renewcommand{\thefootnote}{\fnsymbol{footnote}}
\renewcommand\footnoterule{\vspace*{1pt}%
\color{cream}\hrule width 3.5in height 0.4pt \color{black}\vspace*{5pt}}
\setcounter{secnumdepth}{5}

\makeatletter
\renewcommand\@biblabel[1]{#1}
\renewcommand\@makefntext[1]%
{\noindent\makebox[0pt][r]{\@thefnmark\,}#1}
\makeatother
\renewcommand{\figurename}{\small{Fig.}~}
\sectionfont{\sffamily\Large}
\subsectionfont{\normalsize}
\subsubsectionfont{\bf}
\setstretch{1.125} %In particular, please do not alter this line.
\setlength{\skip\footins}{0.8cm}
\setlength{\footnotesep}{0.25cm}
\setlength{\jot}{10pt}
\titlespacing*{\section}{0pt}{4pt}{4pt}
\titlespacing*{\subsection}{0pt}{15pt}{1pt}
%%%END OF PAGE SETUP%%%

%%%FOOTER%%%
\fancyfoot{}
\fancyfoot[C]{\footnotesize{\sffamily{\thepage}}}
\fancyhead{}
\renewcommand{\headrulewidth}{0pt}
\renewcommand{\footrulewidth}{0pt}
\setlength{\arrayrulewidth}{1pt}
\setlength{\columnsep}{6.5mm}
\setlength\bibsep{1pt}
%%%END OF FOOTER%%%

%%%FIGURE SETUP - please do not change any commands within this section%%%
\makeatletter
\newlength{\figrulesep}
\setlength{\figrulesep}{0.5\textfloatsep}

\newcommand{\topfigrule}{\vspace*{-1pt}%
\noindent{\color{cream}\rule[-\figrulesep]{\columnwidth}{1.5pt}} }

\newcommand{\botfigrule}{\vspace*{-2pt}%
\noindent{\color{cream}\rule[\figrulesep]{\columnwidth}{1.5pt}} }

\newcommand{\dblfigrule}{\vspace*{-1pt}%
\noindent{\color{cream}\rule[-\figrulesep]{\textwidth}{1.5pt}} }

\makeatother
%%%END OF FIGURE SETUP%%%

%%%TITLE, AUTHORS AND ABSTRACT%%%
% NOTE: no [..] optional argument may appear at brace level 0 inside
% \twocolumn[...] -- the first ] would close the argument early.
\twocolumn[
  \begin{@twocolumnfalse}
\sffamily
\begin{center}
{\footnotesize Preprint. This is the un-refereed author version of a manuscript currently under review at \textit{Soft Matter}.}

\vspace{2ex}
{\LARGE\textbf{Tailoring Interfacial Properties of Polymer Grafted Nanoparticle Composites via Loop--Linear Topological Graft Blends}}

\vspace{2.5ex}
{\large Sri Maddukuri,\textit{$^{a\ddag}$} Christopher Mbonu,\textit{$^{b\ddag}$} Arman Moussavi,\textit{$^{c}$} Pinar Akcora,$^{\ast}$\textit{$^{b}$} and Sinan Keten$^{\ast}$\textit{$^{a,c}$}}
\end{center}
\vspace{1.5ex}
{\color{cream}\rule{\textwidth}{1.5pt}}
\vspace{1.5ex}

\noindent\normalsize{Grafting polymers covalently to spherical nanoparticles (-gNPs) enables simultaneous control of dispersion, packing, and interfacial energy. Despite extensive studies on linear-grafted composites, the role of graft chain topology on graft brush conformation and interfacial miscibility with surrounding matrix remains poorly understood. To address this gap, poly(methyl methacrylate) (PMMA) loop-grafted nanoparticles are synthesized using the thiol-ene click reaction that connects thiol ends of linear PMMA grafts with the alkene groups of divinylbenzene. The reaction occurring at low particle solution concentrations converts only a fraction of linears into non-concatenated loops, leaving the quantification of fraction of loops and linears a challenging task for experiments. The mixture of loop and linear grafts on the same particle is instead explored computationally as a new strategy to control the interfacial properties by varying loop graft fraction (\(\lambda_{\text{loop}} = 0\), \(0.5\), and \(1\)). Chemistry-specific coarse-grained molecular dynamics (MD) simulations are employed to investigate this effect of loop graft fraction on properties. Results show that loop grafts swell via threading with both linear grafts and matrix chains in \(\lambda_{\text{loop}} = 0.5\) composite, which topology-resolved entanglement analysis quantifies as loop--matrix and loop--linear primitive-path kinks. This swelling enhances the relative viscosity of loop-grafted nanocomposites as shown in both experiments and simulations. Ultimately, this work resolves how linear chains influence the conformation of loops, and establishes the loop graft fraction, \(\lambda_{\text{loop}}\), as a new control parameter for tuning graft conformation and interfacial mixing in grafted nanoparticle composites.}

\vspace{1.5ex}
{\color{cream}\rule{\textwidth}{1.5pt}}
  \end{@twocolumnfalse} \vspace{0.6cm}
  ]
%%%END OF TITLE, AUTHORS AND ABSTRACT%%%

%%%FONT SETUP - please do not change any commands within this section
\renewcommand*\rmdefault{bch}\normalfont\upshape
\rmfamily
\section*{}
\vspace{-1cm}

%%%FOOTNOTES%%%

\footnotetext{\textit{$^{a}$~Department of Mechanical Engineering, Northwestern University, Evanston, Illinois 60208, United States. E-mail: s-keten@northwestern.edu}}
\footnotetext{\textit{$^{b}$~Department of Chemical Engineering and Materials Science, Stevens Institute of Technology, Hoboken, New Jersey 07030, United States. E-mail: pakcora@stevens.edu}}
\footnotetext{\textit{$^{c}$~Department of Civil and Environmental Engineering, Northwestern University, Evanston, Illinois 60208, United States.}}

\footnotetext{\dag~Supplementary Information (SI) is appended to this preprint, starting on the page following the references.}

\footnotetext{\ddag~These authors contributed equally to this work as co-first authors.}

%%%END OF FOOTNOTES%%%

%%%MAIN TEXT%%%%
\section{Introduction}

Significant advances in the design of polymer nanocomposites have enabled applications ranging from established electronic devices and sensors to next-generation self-healing and shape-memory materials, due to their ability to achieve properties that exceed those of their individual constituents.\cite{29,36,49,54} Controlling the dispersion state of nanoparticles is important to enhance the static and dynamic properties of composites.\cite{38} A well-established strategy is to employ polymer-grafted nanoparticles (polymer-gNPs) in a linear polymer matrix to formulate polymer nanocomposites (PNCs or polymer-gNPCs). This approach enhances mechanical performance, particularly fracture toughness, via entanglements across chain topologies, while optimizing a vast design space that includes nanoparticle size, shape, and chemistry; polymer composition, topology, and degree of polymerization; as well as grafting density and the volume fractions of the grafts.\cite{15,27,28,30,31,32,38,40,41} Neat grafted nanoparticles are found to promote improved packing order via highly interpenetrated graft coronas and to enable more precise tuning of mechanical properties even at high loading levels.\cite{3,4,5,12,20,21,37,39,46,47,48,55}
Theories such as the Daoud-Cotton model for star polymers,\cite{56} the two-layer model for grafted particles,\cite{50} and various extensions and modifications of these models,\cite{31,51} supported by experimental findings and molecular simulations provided insights into the structure, packing, dispersion, dynamics, and mechanical properties of composites and neat polymer-gNPs across a broad range of time and frequency scales.\cite{5,15,27,28,30,31,37,38,39,40,46,48,51,52,57,68}

While parameters such as grafting density and molecular weight are known to govern dispersion, interfacial interactions, and mechanical reinforcement in gNPCs, the impact of chain architecture—specifically looped (ring-like) grafts—has recently emerged as a central research question in designing complex interphases in polymer nanocomposites. Theories on non-concatenated ring-linear polymer blends, such as those by Cates and Deutsch\cite{23} and Sakaue,\cite{11} together with recent computational and experimental studies, demonstrate that rings promote unusual miscibility, enhanced local concentration fluctuations, improved mechanical performance, and altered relaxation dynamics due to threading and topological frustration.\cite{9,10,16,17,18,19,24,25,26,64,65,67}
However, these insights have only recently begun to be extended to grafted nanoparticles, where the presence of a curved surface, finite grafting density, and spatially varying brush concentration creates a qualitatively different interfacial environment. Critically, no prior study has examined how mixed topologies on the same nanoparticle - that is, grafted layers composed of both loop and linear chains - interact with free matrix chains to define interfacial width, chain mobility, entanglement pathways, or nanoparticle dispersion. 

\begin{figure}[!htbp]
 \centering
 \includegraphics[width=\columnwidth]{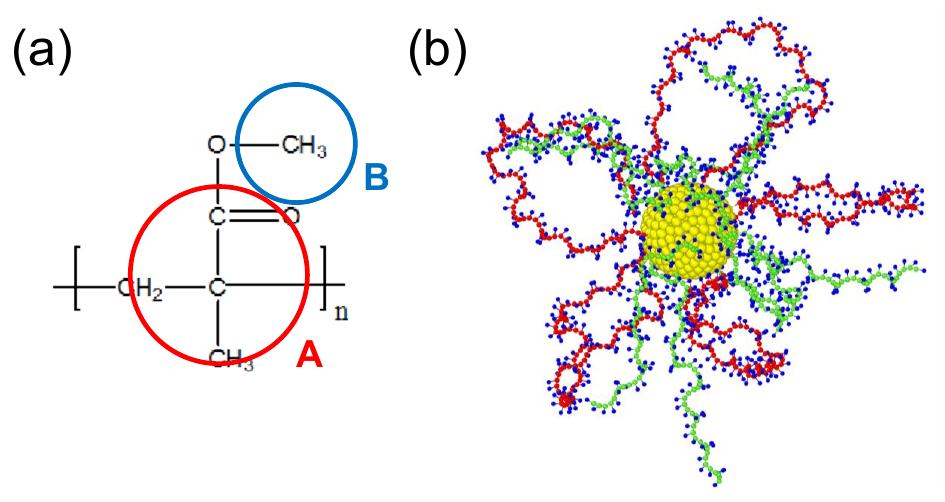}
 \caption{(a) Thermomechanically coarse-grained mapping of poly(methyl methacrylate) (PMMA) using a two-bead model: bead A (red) for the methacrylate backbone and bead B (blue) for the methyl side group.\cite{2}
 (b) Model nanoparticle (NP) with a 50:50 blend of non-concatenated loop (red) and linear (green) PMMA chains covalently tethered to a rigid, hollow spherical silica (yellow) core.}
 \label{Fig1}
\end{figure}

The most recent work by Mbonu et al. sheds light on specifically how chain topology in the form of linear and loops affects interfacial dynamics in athermal poly(methyl methacrylate) (PMMA)-grafted-silica nanocomposites.\cite{59} Experimentally, precise control over the ratio of looped and linear grafted chains on individual nanoparticles remains challenging, as the probability of loop formation depends sensitively on several experimental parameters, including linker concentration, particle size, graft density, and graft chain length. Moreover, quantitatively assessing the influence of fractional loop populations on nanoparticle behavior remains largely unexplored and presents a compelling opportunity for deeper insight.
Subsequently, Lv et al.\cite{74} demonstrated through bead-spring coarse-grained MD simulations that ring-grafted NPs form denser entanglement networks with matrix chains than their linear-grafted counterparts, resulting in superior mechanical strength and toughness, further supporting the hypothesis of the present work. Their systematic variation of the chain stiffness, interaction potential between different grafts and matrix, and the ring and NP size through the assembly fraction \(\varphi_{\text{asse}}\) provides qualitatively transferable insights for the design of experimental loop-gNPC. The present work advances beyond these limiting cases of purely loop or purely linear grafts by blending both topologies on the same NP, introducing the loop graft fraction $\lambda_{\text{loop}}$ as a continuous design variable. A chemistry-specific coarse-grained PMMA model (Fig.~\ref{Fig1}a) with rigid silica cores further enables direct quantitative mapping of simulated structure and viscosity onto companion experiments on synthesized PMMA-grafted silica nanocomposites. Experimental results obtained for neat linear- and loop-grafted NPs and their corresponding nanocomposites are discussed in conjunction with simulation outcomes to elucidate how grafted chain topology collectively governs key material properties, including particle dispersion, miscibility, and viscosity.

Experimentally, looping all linear graft chains is not possible, as mentioned before, due to several factors, including particle solution concentration, which is vital for the click reaction, graft length, and grafting density; rather, only a fraction of linear grafts form loops. Thermal and dielectric measurements reveal that loop-grafted systems deviate more strongly from Fox predictions than their linear-grafted counterparts, which is associated with slower relaxation dynamics as a result of the increased interpenetration of matrix chains and the stronger entropic mixing at the graft–matrix interface. These cooperative dynamics and mixing effects are expected to produce an enhanced dispersion state. MD simulations are employed to directly probe the underlying entropic mixing and nanoparticle dispersion. Further, it is hypothesized that looped graft architectures effectively modify the Flory interaction parameter, enhancing conformational entropy and promoting stronger interfacial interactions.

In this work, loop grafts modeled as non-concatenated loops on NPs behave analogously to non-concatenated rings in ring-linear polymer blends, where threading of linear chains around rings increases conformational entropy and enhances miscibility.\cite{9,10} In gNPCs, such threading occurs through linear grafts threading with loop grafts on the same NP (intra-gNP) and on neighboring NPs (inter-gNP), as well as free linear matrix chains threading through loop grafts. Collectively, these effects lead to higher entropy-driven swelling of the loop grafts and miscibility in the Loop/Linear-gNPC, which comprises a 50/50 blend of loop and linear grafts on each NP (Fig.~\ref{Fig1}b). This enhanced miscibility is associated with a more negative Flory-Huggins interaction parameter \(\chi\) relative to the Loop-gNPC, which comprises 100\% loop grafts.\cite{34} These behaviors are examined in the following sections through chain-conformation analysis, topology-resolved entanglement analysis, and rheological tests, which together rationalize the enhanced graft swelling and interfacial mixing in the Loop/Linear-gNPC relative to the other composites.

\begin{table*}[!t]
 \caption{\ Polymer architecture of simulated material systems.}
 \label{tbl:systems}
 \small
 \begin{tabular*}{\textwidth}{@{\extracolsep{\fill}}>{\raggedright\arraybackslash}p{3.3cm}
 >{\centering\arraybackslash}p{1.3cm}
 >{\centering\arraybackslash}p{1.3cm}
 >{\centering\arraybackslash}p{1.3cm}
 >{\centering\arraybackslash}p{1.3cm}
 >{\centering\arraybackslash}p{1.3cm}
 >{\centering\arraybackslash}p{1.3cm}
 >{\centering\arraybackslash}p{2.3cm}}
 \hline
 \textbf{Material} &
 \textbf{No of linear grafts ($f_{L}$)} &
 \textbf{Chain length of linear graft ($N_{L}$)} &
 \textbf{No of loop grafts ($f_{O}$)} &
 \textbf{Chain length of loop graft ($N_{O}$)} &
 \textbf{No of matrix chains ($f_{M}$)} &
 \textbf{Chain length of matrix chain ($P$)} &
 \textbf{Total molecular weight of grafts per NP ($f_{L}N_{L}+f_{O}N_{O}$)} \\

 \hline
 Linear-gNP & 20 & 50 & - & - & - & - & 1000 \\
 Linear-gNPC & 20 & 50 & - & - & 200 & 50 & 1000 \\
 Loop-gNP & - & - & 10 & 100 & - & - & 1000 \\
 Loop-gNPC & - & - & 10 & 100 & 200 & 50 & 1000 \\
 Loop/Linear-gNPC & 10 & 50 & 5 & 100 & 200 & 50 & 1000 \\
 \hline
 \end{tabular*}
\end{table*}

%%%%%%%%%%%%%%%%%%%%%%%%%%%%%%%%%%%%%%%%%%%%%%%%%%%%%%%%%%%

\section{Methods}

\subsection{Coarse-grained molecular model and system design}
Molecular dynamics (MD) simulations are performed using the Large-scale Atomic/Molecular Massively Parallel Simulator (LAMMPS)\cite{1} in real units. Polymer chains are modeled using the chemistry-specific, two-bead per monomer coarse-grained (CG) PMMA model developed by Hsu et al.,\cite{2} wherein each monomer has a molecular weight (\(M_w\)) of \(100.1~\text{g}/\text{mol}\).\cite{3} The model consists of a backbone bead (A) representing the methacrylate group with \(M_w\) of \(85.1~\text{g}/\text{mol}\), and a side group bead (B) representing the methyl group with a \(M_w\) of \(15~\text{g}/\text{mol}\), as depicted in Fig.~\ref{Fig1}a. This chemistry-specific CGMD model is thermomechanically consistent with PMMA, reproducing its experimental density, chain statistics, and glass transition behavior.\cite{2} This model enables quantitative comparison of structural metrics such as $R_g$, $R_{ee}$, and relative viscosity with experimental values and ensures that the simulation design parameters — grafting density, chain length, and NP size — are physically meaningful and directly mappable onto experimental morphological diagrams, as discussed below. The simulations are not intended to directly replicate experimental design parameters and measurements or absolute timescales, but rather to provide molecular-level mechanistic insight into threading, miscibility, and entanglement topology that is inaccessible through experimental techniques alone.

The bond interactions are characterized with the harmonic bond style, while the angle potentials are assigned with hybrid analytical functions, and the dihedrals are fitted with a multi-harmonic potential. The non-bonded interactions are characterized by a Gromacs-style 12-6 shifted Lennard-Jones (LJ) potential of the form:

\begin{equation}
 U_{\text{nonbond}}(r)
 = 4\,\varepsilon \left[
 \left(\frac{\sigma}{r}\right)^{12}
 - \left(\frac{\sigma}{r}\right)^{6}
 \right]
 + S_{\mathrm{LJ}}(r)
 \label{eqn:lj}
\end{equation}

The shifted LJ potential employs a smoothing function, \(\text{$S_{LJ}$}(r)\), that gradually reduces both the force and energy to zero between an inner cutoff of \(12~\text{\AA}\) and an outer cutoff of \(15~\text{\AA}\).\cite{1} Full details of the force-field parameters are provided by Hsu et al.\cite{2} An integration timestep of \(4~\text{fs}\) was used for this CG model. The nanoparticle is modeled as a rigid, hollow sphere composed of surface beads (shown as cluster of yellow beads in Fig.~\ref{Fig1}b), each with a molecular weight of \(144.16~\text{g}/\text{mol}\), to reproduce a silica of density of \(2~\text{g}/\text{cm}^3\). The LJ potential parameters for the silica NP surface beads are considered to be \(\varepsilon = 2~\text{kcal}/\text{mol}\) and \(\sigma = 4~\text{\AA}\), thus the silica NP-PMMA monomer interaction strength is twice the monomer-monomer interaction strength to reproduce the system’s chemistry as observed in previous simulation and experimental studies.\cite{3,37} These parameters are chosen to ensure the monomers do not phase into the NP sphere during equilibration and the NPs remain farther than the cutoff distance.\cite{39} The surface beads are arranged using the Fibonacci sphere algorithm to obtain a uniform distribution around the NP sphere of fixed radius of \(2~\text{nm}\). These beads are held intact as a whole sphere using the \texttt{rigid/nvt} fix in LAMMPS, while equilibrating the system.

A select number of NP surface beads are chosen - again using the Fibonacci-sphere algorithm - to serve as covalent tethering sites for the polymer chains, anchoring either one end for linear polymer chains (green chains) or both ends for non-concatenated loop chains (red chains), as shown in Fig.~\ref{Fig1}b. Among these tethering sites, a few are selected randomly for grafting loop chains, reflecting the inherently stochastic nature of the thiol–ene click reaction in experiments.\cite{59}
For each non-concatenated loop graft, the two grafting sites are selected as the nearest available grafting sites to each other. This procedure is adopted to approximate the configurational statistics of loop grafts to those of ring polymers. Additionally, for the Loop/Linear-gNPC system, loop and linear grafts are uniformly distributed around the NP to produce a well-blended composite that is assumed to resemble the experimentally prepared sample. The grafting density used for all five systems is \(0.4~\text{chains}/\text{nm}^2\), corresponding to 20 grafts per NP, which is comparable to the approximately 15 grafted chains per NP in the synthesized samples.

Four individual grafted particles are then arranged on a face-centered cubic (FCC) Bravais lattice to achieve a high initial packing density before equilibration (as shown in the front view of the simulation box in Fig.~S1), after which the systems are equilibrated towards their lowest free-energy minimum.\cite{3,4,5} Prior to equilibration, a free linear polymer matrix is introduced into the gNP systems to model the composites with 10 wt\% silica core loading, which is the same as the synthesized samples. Periodic boundary conditions are imposed in all three spatial directions to emulate the bulk behavior of the material. All polymer chains - both grafted and matrix chains - are generated using a self-avoiding random walk algorithm.

In the MD simulations, two cases of non-concatenated loop grafts (grafts that start and end on the same NP) are considered: (i) particle systems with 100\% loop-grafted NPs dispersed in a free matrix, referred to as Loop-gNPC, and (ii) particle systems with an equal blend of loop and linear grafts on the same particle dispersed in a free matrix, referred to as Loop/Linear-gNPC. Henceforth, PNC material systems that consist of a linear free polymer matrix are termed -gNPCs, whereas those without matrix chains are termed -gNPs. The primary system of interest, Loop/Linear-gNPC, consists of silica nanoparticles of radius $R_{\mathrm{NP}} = 2$ nm grafted with a 50/50 blend of loop and linear grafts (with volume fraction $\phi_{\mathrm{Loop}} = \phi_{\mathrm{Linear}} = 0.04$, Fig.~\ref{Fig1}b), dispersed in a free polymer matrix ($\phi_{\mathrm{Matrix}} = 0.82$, Fig.~S1), and is benchmarked against several other configurations. The benchmark systems include Linear-gNPC ($\phi_{\text{linear}} = 0.08$) and matrix-free Linear-gNP ($\phi_{\text{linear}} = 0.75$) with 100\% linear grafts, as well as Loop-gNPC ($\phi_{\text{loop}} = 0.08$) and matrix-free Loop-gNP ($\phi_{\text{loop}} = 0.75$) with 100\% loop grafts. To facilitate comparison across three graft topologies, the loop graft fraction is defined as \(\lambda_{\text{loop}}\) = number of loop grafting sites / total grafting sites, with 20 grafting sites per NP in all systems. This gives \(\lambda_{\text{loop}} = 0\) for Linear-gNP and Linear-gNPC, \(\lambda_{\text{loop}} = 0.5\) for Loop/Linear-gNPC, and \(\lambda_{\text{loop}} = 1\) for Loop-gNPC and Loop-gNP.

The polymer composition of all five material systems is summarized in Table~\ref{tbl:systems}. In this study, the linear grafts have a degree of polymerization (DP) of \(N_L = 50\) monomers, the loop grafts have \(N_O = 100\) monomers, and the linear matrix chains have \(P = 50\) monomers. Hence, the ratio of matrix-chain DP to graft-chain DP, \(P/N\), is 1 for Linear-gNPC and 0.5 for Loop-gNPC. Together with the chosen graft chain lengths, the grafting density ensures that each NP carries the same total grafted polymer molecular weight, \(M_w \approx 100~\text{kDa}\) (about 1000 monomers), in all simulated material systems. Additionally, the experimental composites were prepared under comparable regimes of 0.5 for Linear-gNPCs and 0.2 for Loop-gNPCs, at a chain density of \(\sigma = 0.022~\text{chains}/\text{nm}^2\), corresponding to approximately 15 grafted chains per NP, as explained below. When these design parameters are mapped onto the composite morphology diagram of \(\sigma\) versus \(P/N\) proposed by Kumar et al.\cite{36} and Koh et al.,\cite{15} they lie in the well-dispersed regime for grafted NPs and indicate wet-brush behavior (\(P \leq N\)) with a chemically identical polymer melt swelling the particle brush and resulting in a negative Flory-Huggins interaction parameter.\cite{40,41} This regime supports the objective of the work, which is to study the miscibility of blends of topologically compatible grafts and matrix chains in a nanocomposite. The simulated system density, volume fraction of NP, and corresponding weight fractions of the NP and polymers in each system after equilibration are summarized in Table~S1\dag. 
% At the end of equilibration, -gNP systems have a density of approximately \(1.72~\text{g}/\text{cm}^3\) with \(28~\text{wt}\%\) NP, whereas -gNPCs have a density of \(1.82~\text{g}/\text{cm}^3\) with \(10~\text{wt}\%\) NP. 

\subsection{MD equilibration protocol}

It is essential that the systems - particularly the polymer chains - reach their lowest free energy state prior to conformational and dynamic characterization. To achieve this, the whole equilibration is organized into three sequential phases: generation, cyclic equilibration, and controlled cooling.\cite{73} In the generation phase, a soft interatomic cosine potential under an isothermal-isochoric (NVT) ensemble was first applied for \(0.4~\text{ns}\) at a temperature of \(1000~\text{K}\) to remove any structural artifacts that are introduced by the initial self-avoiding random-walk polymer chain construction. This was followed by a series of high-pressure isothermal-isobaric (NPT) ensemble runs, from \(100~\text{atm}\) at \(1000~\text{K}\), designed to relieve residual stress and approach the target pressure of \(1~\text{atm}\) at \(1000~\text{K}\). Specifically, the system was equilibrated for \(8~\text{ns}\) at \(100~\text{atm}\), then the pressure was reduced to \(10~\text{atm}\) and subsequently to \(1~\text{atm}\), with \(8~\text{ns}\) of equilibration at each step. A final \(8~\text{ns}\) run at \(1~\text{atm}\) was performed to ensure that bulk thermodynamic properties such as density, volume, pressure, and temperature plateaued.

The subsequent “cyclic equilibration” phase is crucial, during which the evolution of the chain-level structural metrics - \(R_g\), \(R_{ee}\), inter-NP spacing, and MSID - is monitored over the total \(1.5~\mu\text{s}~(1500~\text{ns})\) equilibration at \(1~\text{atm}\). Equilibration was implemented as 75 cycles of alternating ensembles, each consisting of \(18~\text{ns}\) in NVT followed by \(2~\text{ns}\) in NPT \((75 \times [18 + 2] = 1500~\text{ns})\), at an elevated temperature of \(1000~\text{K}\). The elevated temperature was used to accelerate polymer relaxation kinetics, allowing chains to approach their free-energy minima more quickly.\cite{3} Short NPT runs interleaved between longer NVT runs are included to allow the cell size and density to adjust, relieving residual pressure and enabling chains to adopt more relaxed conformations.

The final “controlled cooling” phase was performed using the NPT ensemble at \(1~\text{atm}\) to bring the system from \(1000~\text{K}\) to \(300~\text{K}\), matching room-temperature experimental conditions. A five-step schedule was used: (i) NPT at \(1000~\text{K}\) for \(20~\text{ns}\), (ii) linear cooling to \(600~\text{K}\) over \(20~\text{ns}\), (iii) a \(20~\text{ns}\) hold at \(600~\text{K}\), (iv) cooling to \(300~\text{K}\) over \(20~\text{ns}\), and (v) a \(20~\text{ns}\) stabilization at \(300~\text{K}\) and \(1~\text{atm}\) to settle density and box dimensions. Across the generation, cyclic equilibration and controlled cooling phases, a total of \(1.6324~\mu\text{s}~(1632.4~\text{ns})\) of relaxation was carried out to minimize kinetic trapping and to obtain a statistically representative distribution of polymer conformations that supports graft and/or matrix entanglement formation. Throughout, a momentum correction was applied every 10 timesteps to remove net drift - particularly important at low grafting densities - without damping internal motions or impeding conformational relaxation.\cite{3}

%%%%%%%%%%%%%%%%%%%%%%%%%%%%%%%%%%%%%%%%%%%%%%%%%%%%%%%%%%%

\begin{table*}[!t]
 \caption{\ Characteristics of the synthesized linear- and loop-gNPs.}
 \label{tbl:exp_systems}
 \small
 \renewcommand{\arraystretch}{1.15}
 \begin{tabular*}{\textwidth}{@{\extracolsep{\fill}}>{\raggedright\arraybackslash}p{2.5cm}
 >{\centering\arraybackslash}p{1.6cm}
 >{\centering\arraybackslash}p{1.6cm}
 >{\centering\arraybackslash}p{2.2cm}
 >{\centering\arraybackslash}p{2.0cm}
 >{\centering\arraybackslash}p{1.6cm}
 >{\centering\arraybackslash}p{1.6cm}}
 \hline
 \textbf{Material} &
 \textbf{\(\overline{M}_n\) (kDa)} &
 \textbf{\DJ} &
 \textbf{\(\sigma\) (chains/nm\(^2\))} &
 \textbf{\(D_h\) (nm)} &
 \textbf{\(\phi_{\text{chains}}\)} &
 \textbf{\(T_g\) (K)} \\
 \hline
 Linear-gNP & 55.3 & 1.43 & 0.022 & 250 & 0.44 & 402 \\
 Loop-gNP & 116.0 & 2.42 & -- & 230 & 0.44 & 410 \\
 \hline
 \end{tabular*}
\end{table*}

\section{Experimental Section}

\subsection{Synthesis of linear and loop PMMA-gNPs}

Methyl methacrylate (MMA, 98\%) was purchased from Polymer Source. 4-Cyanopentanoic acid dithiobenzoate (CPDB, 97\%), diethyl ether, 2-mercaptothiazoline (98\%), 4-(dimethylamino) pyridine (DMAP) (99\%), N,N'-dicyclohexylcarbodiimide (DCC) (99\%), N-Butylamine (99.5\%), divinylbenzene (DVB) (88\%), tetrahydrofuran (THF), dichloromethane (DCM), cyclohexane, toluene, methanol, and acetone (all ACS grades) were purchased from Sigma-Aldrich. 2,2’-Azobis(isobutyronitrile) (AIBN; 98\% technical grade) was recrystallized from methanol. Unfunctionalized silica nanoparticles (SiO$_2$ NPs) (15 nm nominal diameter) in methyl ethyl ketone (MEK) were donated by Nissan Chemical Industry. All other chemicals were used as received.

Following the procedure detailed in the authors' previous work,\cite{59} loop-grafted particles were prepared from their linear-grafted precursors. The linear PMMA-grafted nanoparticle was first synthesized via the Radical Addition–Fragmentation Chain Transfer (RAFT) polymerization mechanism, using CPDB as the chain transfer agent (CTA). Specifically, 130 mg of CPDB-anchored SiO$_2$ nanoparticles (NPs) were mixed with the monomer (MMA) and the initiator (AIBN) at molar ratios of 0.1 (initiator: CTA) and 1500 (monomer: initiator). The THF solution was then sealed in a two-neck flask and subjected to three cycles of freeze–pump–thaw degassing. The reaction was then conducted in an oil bath maintained at $65~^\circ\text{C}$ with continuous stirring for 8~h. Polymerization was terminated by rapidly cooling the reaction flask in liquid nitrogen. To separate the grafted PMMA chains from free polymer, ethanol was added dropwise to the THF solution until turbidity appeared. The mixture was then centrifuged at 7000 rpm for 10 min to collect the solid fraction. This purification step was repeated three times until no turbidity was observed upon further ethanol addition. Successful removal of free chains was verified by Thermo-Gravimetric Analyzer (TGA) after each washing cycle, as no additional changes in PMMA weight loss were detected. Next, the linear PMMA-grafted NPs were dispersed in toluene at a concentration of 20 mg/mL and degassed by three cycles of freeze–pump–thaw. A volume fraction of 0.1 (v/v) of N-butylamine was added to the solution under nitrogen flow using a syringe, and then allowed to react for 12~h at room temperature. After the reaction, the thiolated (SH-) PMMA particles were precipitated with ethanol three times and redissolved in toluene. Finally, the linear SH-PMMA-g-NPs (119 mg) were dispersed in toluene as a dilute particle solution at 2.5 mg/mL. The radical-mediated thiol–ene click reaction was carried out after adding the crosslinker agent, DVB (0.6 mL), and AIBN initiator (1.34 mL) to the linear-grafted particles to form loop-grafted chains on NPs (Loop PMMA-gNPs). The click reaction took place at $90~^\circ\text{C}$ in an oil bath for 48~h.

\subsection{Characterization of the linear and loop PMMA-gNPs and their composites}

Gel Permeation Chromatography-Light Scattering (GPC/LS): The Linear-gNP and Loop-gNP were etched with hydrofluoric acid, and the free chains were collected and dissolved in toluene at 5 mg/mL. The number-average masses of the PMMA chains were measured using the GPC/LS, equipped with a VARIAN PL 5.0~$\mu$m Mixed-C gel column (7.5 mm ID), LS detector (miniDawn, Wyatt Technology), and a refractive index (RI) detector (Optical rEX, Wyatt).

Thermo-Gravimetric Analysis (TGA): The TGA was used to analyze the thermal decomposition rate of the Linear-gNP and Loop-gNP samples. Both the weight percentage of PMMA and decomposition temperature were determined using the TGA, Q50 (TA Instruments) under nitrogen flow rate of 20 mL/min at a heating rate of 20 K/min between 303 to 773 K.

Dynamic Light Scattering (DLS): A Zetasizer Nano S (Malvern Instruments) utilizing a He-Ne laser with a 633 nm wavelength and a detection angle of 173° was used for DLS analysis. 0.1 mg/mL PMMA-grafted NPs were dispersed in toluene and subjected to probe sonication followed by bath sonication prior to measurements. Each measurement was conducted for 15 sec, with results averaged over 13 runs at 25 °C.

Small Angle X-Ray Scattering (SAXS): SAXS patterns of the samples were obtained at beamlight at the National Synchrotron Light Source II of Brookhaven National Laboratory. The air-background subtracted data were fit to the Unified model equation,\cite{69} as shown in the SI\dag.

Differential Scanning Calorimetry (DSC): DSC was employed to investigate thermal transitions in neat grafted particles and their composites. Measurements were carried out using a DSC250 (TA Instruments) and were conducted by loading about 4--10 mg of the samples in a sealed standard Tzero aluminum pan. Prior to the measurements, baseline calibration was performed using a sapphire standard, while the cell constant and temperature calibrations were carried out using an indium reference. All thermal analyses were conducted under a nitrogen atmosphere with a flow rate of 50~mL/min. The samples were first heated at a rate of 20 K/min to 453 K, held isothermally for 5 min to achieve equilibrium, and then subsequently cooled to 333 K at the same rate. This thermal cycle was repeated twice to confirm the reproducibility of the results. The glass transition temperature ($T_g$) was obtained from the midpoint inflection of the second heating scan of the heat capacity ($C_p$) curve.

Rheology Experiments: Linear viscoelastic measurements were conducted in the ARES-G2 strain-controlled rheometer (TA Instruments) using an 8-mm parallel plate. Time-temperature superposition (TTS) curves were obtained at 413, 433, 453, and 473 K, and the frequency range was 0.1 - 100 rad/s for each temperature. The reference temperature was 473 K.

Table~\ref{tbl:exp_systems} summarizes the characteristic parameters from the experiment for the Linear- and Loop-gNPs with their number-average molecular weights (\(\overline{M}_n\)), dispersity (\DJ), grafting density (\(\sigma\)), hydrodynamic diameter (\(\text{D}_h\)), volume fraction of the PMMA chains on NP (\(\phi_{\text{chains}}\)), and \(\text{T}_g\).

\subsection{Preparation of PMMA nanocomposites}

The Linear-gNPC and Loop-gNPC prepared for this study each contained 10 wt\% silica core loading and were dispersed in 38~kDa PMMA matrix. Before composite preparation, TGA was conducted on Linear-gNP and Loop-gNP, which showed weight losses of 29\% and 26\%, respectively. To create 150~mg nanocomposites with 10 wt\% silica core loading by mass, 22.8~mg Linear-gNP and 20.5~mg Loop-gNP were used. The PMMA-grafted NPs in 10~mL toluene were mixed the PMMA solution and sonicated for 1 h using an ultrasonic bath and then mixed for 4~h in a vortex. The PMMA nanocomposite solutions were cast into PTFE dishes and left to dry for 72~h in a fume hood, allowing the solvent to evaporate completely. Subsequently, the resulting films were annealed under vacuum at 150~$^{\circ}$C for 24~h to remove residual solvent for structural equilibrium. 

%%%%%%%%%%%%%%%%%%%%%%%%%%%%%%%%%%%%%%%%%%%%%%%%%%%%%%%%%%%

\section{Results and Discussion}

\subsection{On synthesis and characterization of linear- and loop-grafted nanoparticles and their composites}

\begin{figure}[!htb]
 \centering
 \includegraphics[width=0.8\columnwidth]{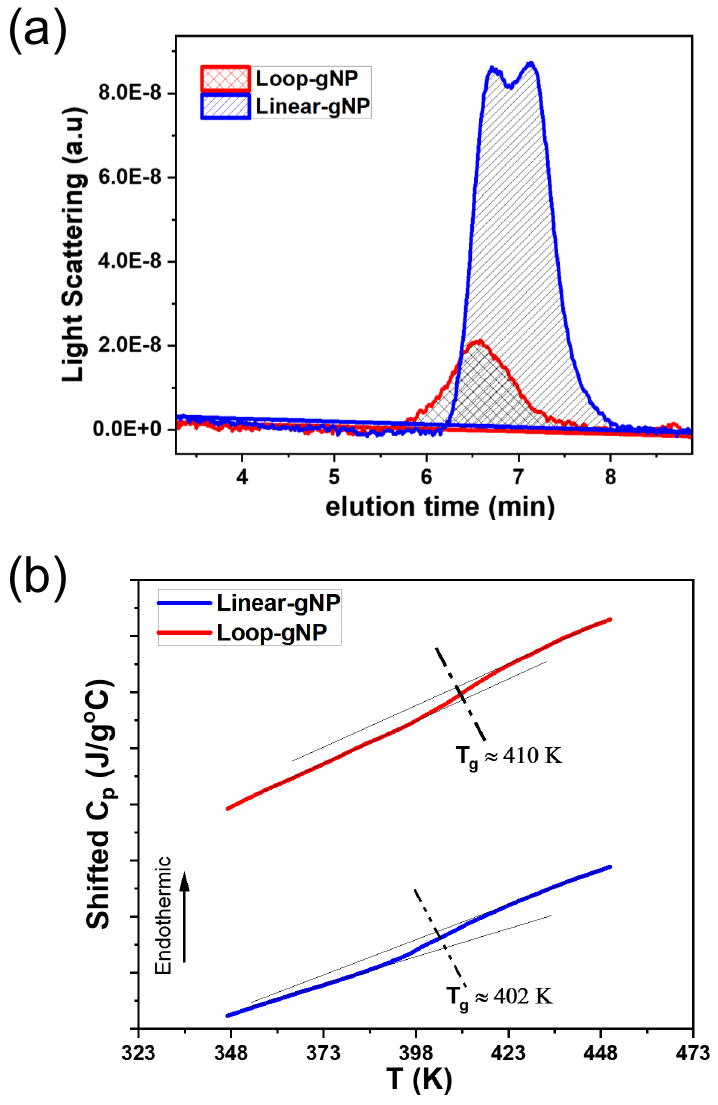}
 \caption{(a) GPC/LS traces of the synthesized grafted chains before and after thiol-ene click reaction (Linear-gNP: blue and Loop-gNP: red). (b) Heat capacity changes of Linear-gNPs and Loop-gNPs.
}
 \label{Fig2}
\end{figure}

The Loop-gNP synthesized for this work follows a protocol similar to that reported in the previously published Mbonu et al.\cite{59} and exhibits an approximately twofold higher molecular weight than the Linear-gNP, as confirmed by GPC/LS data in Fig.~\ref{Fig2}a. Shown in Table~\ref{tbl:exp_systems}, the dispersity (Ð) of the Loop-gNP increases when compared to its Linear-gNP precursor. As a result, the distribution of weight fractions for different masses for linear chains before and after the thiol-ene click reaction is given in Fig.~S2a\dag. The broadness in the cumulative weight fractions of molar masses for the post-reaction sample suggests that some chains are longer (as seen with the doubled molecular weight) and coexist with the shorter linear chains. This result simply verifies that the thiol-ene click reaction does not convert all linear grafts into loops.

In addition, the colloidal stability of particles before and after the click reaction was analyzed by DLS. The z-average intensity distributions of the hydrodynamic diameter (\(\text{D}_h\)) for Linear- and Loop-gNP are comparable, as shown in Fig.~S2b\dag. This similarity indicates the absence of significant interparticle bridging during the click-chemistry grafting process, which was carried out at a highly dilute concentration (2.5 mg/mL). These conditions effectively suppress particle–particle coupling, consistent with the non-concatenating nature of the loop architecture. The Linear-gNP and Loop-gNP have \(\text{T}_g\)s of 402 K and 410 K, respectively (Fig.~\ref{Fig2}b). Consistent with the recent findings, increasing temperature in the Loop graft is attributed to reduced free ends after the click reaction, which drops the conformational entropy of the chains.\cite{59} An equimolar mixture of these particles (i.e., blending the neat linear-gNPs with loop-gNPs in solution) resulted in an 8 K drop in \(\text{T}_g\) with reference to the Linear-gNP sample shown in Fig.~S3a\dag, measured at equal cooling (0.2 K/min) and heating scan (20 K/min). The \(\text{T}_g\) in neat linear-gNP originates from the cooperative segmental motion of grafted polymer chains and is strongly correlated with the extent of chain interdigitation, which, in turn, influences the system's packing characteristics (i.e., fragility).\cite{60,62,70} These combined effects are very sensitive to certain parameters such as chain density and molecular weight. The resulting packing structure is governed by the available free volume within the neat grafted-particle architecture and can be systematically tuned for specific needs.\cite{70}
% These results provide compelling evidence for distinct chain conformations in these particle systems, motivating a detailed investigation of their microstructure; hence, MD simulations were employed to gain mechanistic insight beyond what can be directly accessible experimentally.

% Linear and looped graft chains on the same NP form complex interphases that affect interactions with matrix chains.

The dispersion of particles in Loop-gNPC is expected to be more sterically repulsive than its linear counterpart. The SAXS profiles of two linear and loop samples are fitted to a two-level Unified model using eqn~(S1)\dag\cite{71,61,69} as shown in Fig.~S3b\dag. The fitting parameters are summarized in Table~S2\dag. The samples exhibit a high fractal dimension \(p_1 \approx 4\), consistent with sharp interphases of particles across the composites, and the secondary structural sizes \(R_{g2}\) are found to be \(676~\text{\AA}\) for the Linear-gNPC and \(536~\text{\AA}\) for the Loop-gNPC. The smaller aggregate size in the Loop-gNPC sample is attributed to steric repulsion and the threading of matrix chains within the looped-chain architecture. Secondary structures of larger agglomerates appear at a higher relative population in Linear-gNPC \(\left(G_2/G_1 = 66\right)\) than in Loop-gNPC \(\left(G_2/G_1 = 38\right)\). The primary particle size \(R\) is calculated as \(R = \sqrt{\tfrac{5}{3}}\,R_{g1}\), giving \(R \approx 10.5~\text{nm}\), where \(R_{g1}\) is the primary size of the core particle.  

% This increased spacing facilitates the threading and penetration of linear matrix chains through the looped corona, in full agreement with the MD simulations, which show that loop grafts promote improved mixing and, consequently, maintain uniform NP dispersion. As expected, the experimental measurements capture a convolution of both intra- and inter-nanoparticle threading contributions, which collectively govern the observed mixing behavior.

Calorimetric measurements (Fig.~S4\dag) reveal an insignificant increase in \(\text{T}_g\) (approx. 3–4 K) for both grafted composites relative to their neat polymer. Notably, the difference in \(\text{T}_g\) between the Linear-gNPC and Loop-gNPC is within experimental uncertainty, indicating that the grafting topology has a negligible influence on their interfacial cooperative motion at the grafting density, molecular weight, and NP loading studied here.

The current experimental results indicate some effect of chain topology on particle dispersion and \(\text{T}_g\), which appears significant given the low fraction of looped chains in composites with low (10 wt\%) particle loading. Therefore, MD simulations on varying loop graft fraction, \(\lambda_{\text{loop}}\), as discussed below, elucidate how graft topology governs chain conformation, interfacial mixing, and viscosity. These findings are critical for guiding the experimental design of grafted-nanoparticle composites in a meaningful way for future studies.

\subsection{Chain conformation and particle dispersion across loop graft fractions}

In MD simulations, as the systems are brought to near-ambient conditions by the end of equilibration, the radius of gyration (\(R_g\)), polymer end-to-end distance (\(R_{ee}\)), inter-NP distance, mean-squared internal distance (MSID), and entanglements in the system are examined to infer graft chain conformation and miscibility in the nanocomposites. A detailed description of the formulations of these metrics (eqn~(S2-4)) is provided in the SI\dag.

\begin{figure}[!htb]
 \centering
 \includegraphics[width=0.9\columnwidth]{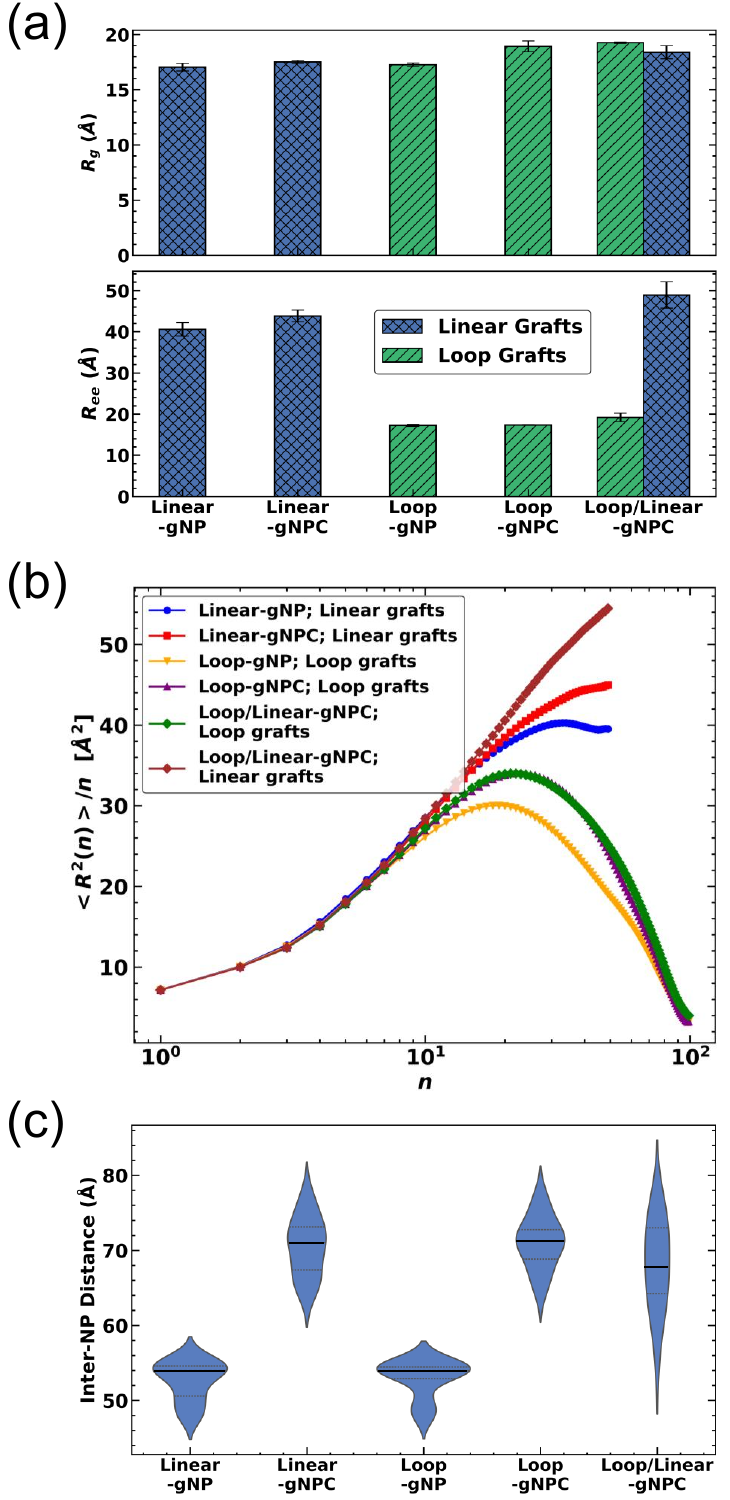}
 \caption{(a) Radius of gyration ($R_g$, top) and end-to-end distance ($R_{ee}$, bottom) of linear and loop polymer grafts in all five simulated systems. All data are obtained after $1.63~\mu\text{s}$ of relaxation, as stated in the Methods section above (distances in \AA). Error bars represent standard deviations over three independent simulations. (b) Mean-squared internal distance (MSID), $\langle R^{2}(n)\rangle / n$, as a function of segment size $n = |i-j|$ along the grafted polymer chains, averaged over all monomer pairs with $i<j$ and $j \in [1, N]$. Legend convention: ``System; X grafts'' denotes graft chains of type X within the named system (e.g., ``Loop/Linear-gNPC; Linear grafts'' = linear grafts in the Loop/Linear-gNPC system). Each curve is the average of three independent trials for each system. Error bars are smaller than the marker size and are omitted for clarity. (c) Violin plots of the inter--NP distance distribution of all five composite architectures. Solid and dashed lines within each violin denote the median and interquartile range, respectively.}
 \label{Fig3}
\end{figure}

The final average values of $R_g$ and $R_{ee}$ are evaluated for individual graft chains across the five systems, as shown in Fig.~\ref{Fig2}c. For the linear grafts, the final \(R_g\) is largest in Loop/Linear-gNPC (\(\sim 18.4~\text{\AA}\)), followed by Linear-gNPC (\(\sim 17.5~\text{\AA}\)) and Linear-gNP (\(\sim 17.0~\text{\AA}\)); for the loop grafts, \(R_g\) is comparable in Loop/Linear-gNPC (\(\sim 19.3~\text{\AA}\)) and Loop-gNPC (\(\sim 18.9~\text{\AA}\)), and lowest in Loop-gNP (\(\sim 17.3~\text{\AA}\)). Because the grafted and matrix polymers are chemically identical, grafts adopt more extended conformations in gNPC systems than their matrix-free gNP counterparts. This increased swelling arises from the elastic contribution to the free energy of mixing at the graft–matrix interface, which favors chain expansion and interpenetration.\cite{58,60,61,64} Hence, the increased brush size in the composite is attributed to greater threading of linear chains (grafts or matrix) with loop grafts. In loop/linear-gNPC, this behavior is further amplified by more extensive threading of loop grafts with both linear grafts (via intra- and inter-nanoparticle threading) and free linear matrix chains, as discussed below. This phenomenon is similar to the entropic mixing observed in linear/ring blends of chemically identical chains.\cite{9,10,64,65,67} The threading of linear grafts around loop grafts in Loop/Linear-gNPC increases the \(R_{ee}\) of the linear grafts by approximately $\sim 10\%$ compared to Linear-gNPC and $\sim 17\%$ compared to Linear-gNP, as shown in Fig.~\ref{Fig3}a.

Consistent with the \(R_g\) and \(R_{ee}\) trends, the radial profiles in Fig.~S5\dag, defined as the distance of each graft-chain bead from its grafting site,\cite{10} reveal extended loop conformation. The loop grafts in Loop/Linear-gNPC (green curve) follow a slightly extended linear scaling relationship, \(R \sim N\), up to a higher monomer index \(N_i\) in the concentrated polymer brush (CBP) regime, which partially subdues the topological constraint of tethering back to the NP. The linear grafts in all systems obey ideal random-walk coil statistics (\(R \sim N\)) in the CBP regime. However, in the semi-dilute polymer brush (SDPB) regime, they exhibit power-law scaling \cite{20,21,31} with \(R \sim N^{0.51}\), \(N^{0.55}\), and \(N^{0.62}\) for Linear-gNP (blue), Linear-gNPC (red), and Loop/Linear-gNPC (brown), respectively. The exponent of 0.51 in Linear-gNP, in the absence of a free matrix, is consistent with previous works\cite{20,21,31} and indicates that once monomers extend beyond the highly concentrated brush region near the NP core, they adopt conformations close to an ideal random-walk coil due to increased free volume. By contrast, the exponent of 0.55 for linear grafts in Linear-gNPC suggests that the presence of free polymer matrix causes additional stretching of the grafted chains. The larger exponent of 0.62 for the linear grafts in the Loop/Linear-gNPC system exceeds the theoretical value for a self-avoiding walk in a good solvent, indicating that the conformational statistics in Loop/Linear-gNPC correspond to highly stretched and swollen loop and linear grafts.

To further characterize the intrachain conformations of the simulated polymer blends, the reduced MSID, $\langle R^2(n)\rangle / n$ (eqn~(S4)),\cite{6,7,8,16,22} for the grafts is shown in Fig.~\ref{Fig3}b. The increase in MSID with sub-chain segment size $n$ reflects the correlation between bond vectors, and the subsequent decay of this correlation manifests as a plateau in MSID at large $n$ for open chains such as linear grafts and matrix chains. For linear grafts in Linear-gNP (blue, Fig.~\ref{Fig3}b), a linear scaling $\langle R^2(n)\rangle \sim n$ is observed for sufficiently long subchains as they approach ideal Gaussian coil statistics.\cite{6,7,16} This behavior is clearly evident in the asymptotic plateau of the reduced MSID, which reaches a constant value of $\approx 40$~\text{\AA}$^2$ at $n \approx 40$. Furthermore, at larger subchain sizes \(n\), the reduced MSID exhibits a pronounced dependence on chain topology and polymer blend composition.\cite{7,16} Specifically, grafts in composites are significantly more stretched than those in the corresponding gNPs because dissolving short free linear matrix chains into the interstitial regions between grafted nanoparticles swells the brush layers.\cite{41} This effect is evidenced by the higher MSID plateaus for the linear grafts in composites (brown and red, Fig.~\ref{Fig3}b). In fact, the MSID of linear grafts in Loop/Linear-gNPC remains nearly un-plateaued and displays long-range bond correlations, indicating highly extended conformations driven by threading with loop grafts.

For loop grafts, the MSID reaches a maximum before decaying sharply, a turnover that directly reflects the loop topology. This behavior promotes compact, globule-like conformations, particularly at the high loop volume fraction, such as in Loop-gNP ($\phi_{\text{loop}} = 0.75$), where non-concatenation constraints and loop-loop overlap are dominant (yellow, Fig.~\ref{Fig3}b) in the absence of matrix.\cite{7,16,19,25,53} This compact conformation is less pronounced in the composites, where lower loop volume fractions reduce the topological constraints. These results highlight that the non-concatenation constraint remains a major driver of the chain-length-dependent, non-Gaussian behavior of loops even at large $n$, after excluded-volume effects have largely decayed.\cite{7,25}

Fig.~\ref{Fig3}c shows the distribution of center-to-center distances between NP pairs. The median inter-NP distance is \(\sim 54~\text{\AA}\) for both gNP systems and increases to \(\sim 71~\text{\AA}\) for Linear-gNPC and Loop-gNPC, owing to the presence of approximately \(82\%\) free linear matrix chains by volume. In all systems, the median lies below the nearest-neighbor spacing of the initial FCC arrangement, \(L/\sqrt{2}\) (\(\approx 58~\text{\AA}\) for the gNPs and \(\approx 80~\text{\AA}\) for the gNPCs, where \(L\) is the simulation box length), indicating modest deviations from ideal FCC packing after equilibration.\cite{3,4} These inter-gNP distance distributions of the composites also support the initial validation of the systems using the morphological diagram by Koh et al.,\cite{15} indicating that graft--matrix interdigitation maintains good NP dispersion.
Loop/Linear-gNPC exhibits a slightly lower median (\(67.8~\text{\AA}\)) and a broader distribution (interquartile range of 64.2--73.0~\AA) than the rest. However, the limited statistics of a four-NP cell do not allow the broader distribution to be attributed specifically to loop--linear threading. Instead, it is conjectured that the broadening originates from the mixed graft layer itself. Because loop sites are selected at random among the grafting sites to approximately ensure loops are uniformly distributed, each NP pair in Loop/Linear-gNPC (\(\lambda_{\text{loop}} = 0.5\)) faces a different local arrangement of loop and linear grafts, which varies the extent of graft interdigitation and inter-gNP entanglement from gNP pair to pair. Thus, the distribution width may depend on both \(\lambda_{\text{loop}}\) and the local graft arrangement. Simulations with more grafted-NPs are required to test this conjecture and resolve NP dispersion directly.

\begin{figure*}[!t]
 \centering
 \includegraphics[width=0.9\textwidth]{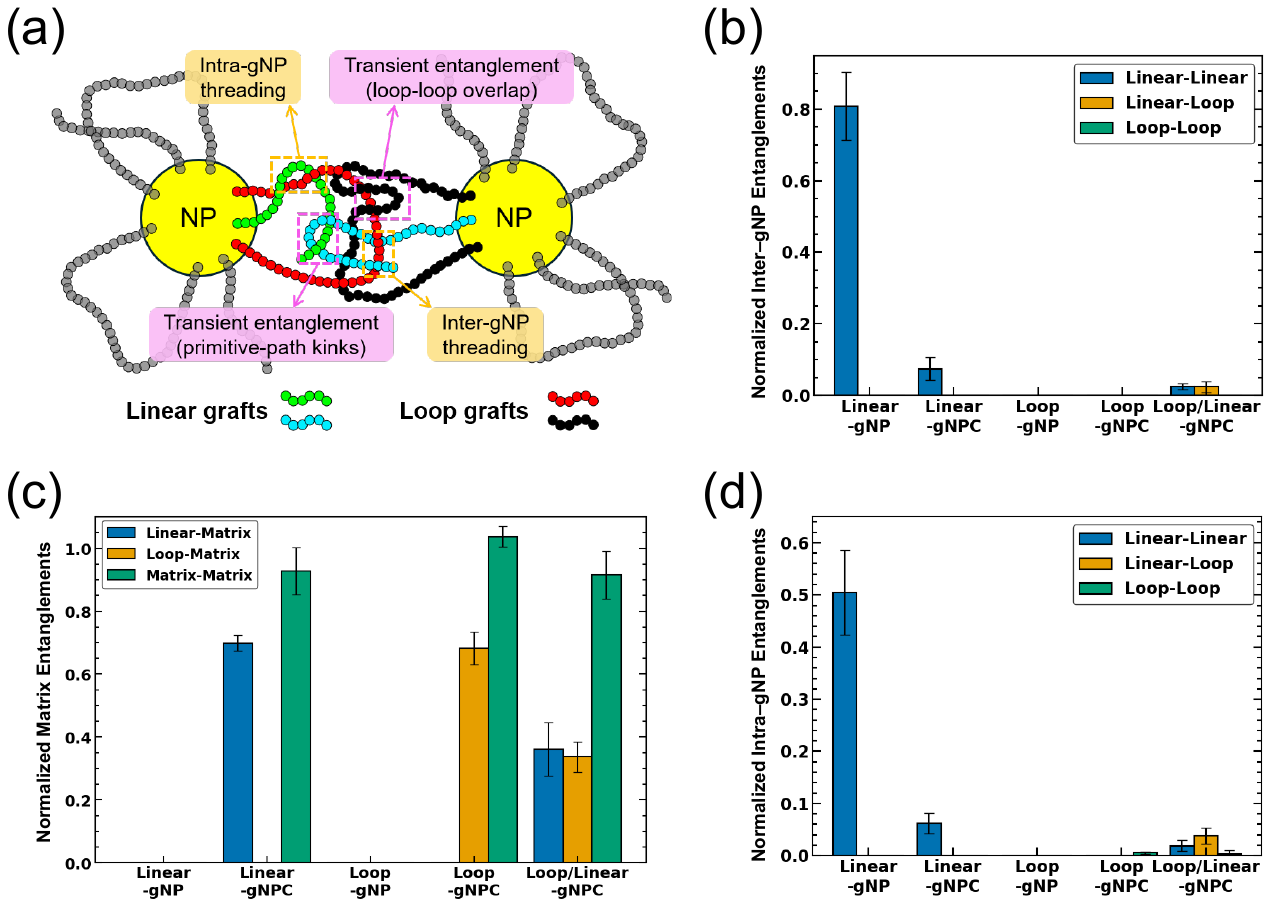}
 \caption{(a) Schematic of entangled polymer-graft blends showing transient loop-loop overlap (red and black), transient linear-linear and linear-loop inter-gNP entanglements (sky-blue with green or red), and intra-gNP and inter-gNP threading of a linear graft around a loop graft. (b) Normalized Inter-gNP entanglements decomposed into Linear–Linear, Linear–Loop, and Loop–Loop contributions across all simulated systems. (c) Normalized matrix entanglements decomposed into Linear–Matrix, Loop–Matrix, and Matrix–Matrix contributions. (d) Normalized Intra-gNP entanglements decomposed into Linear–Linear, Linear–Loop, and Loop–Loop contributions. In the legend of all panels, "Linear" and "Loop" refer to linear and loop grafts, respectively, and "Matrix" refers to free linear matrix chains. Error bars indicate standard deviations over three independent simulations.}
 \label{Fig4}
\end{figure*}

\subsection{Interfacial miscibility of topological polymer blends}

Fig.~\ref{Fig4}a schematically illustrates the interfacially mixed polymer blend formed between two NPs grafted with chemically identical linear and loop polymer chains, serving as a visual representation to distinguish between topological entanglements and loop--loop overlap. As the grafted and matrix chains relax, entropic driving forces promote mixing and interpenetration, leading to the formation of entanglements within the topological blend of loop and linear chains.\cite{9,10,16,17,18,19} In this study, the focus is on quantifying inter-gNP entanglements \(\langle Z_{\text{Inter gNP}}\rangle\), intra-gNP entanglements, graft-matrix entanglements \(\langle Z_{\text{graft-mat}}\rangle\), and matrix-matrix entanglements \(\langle Z_{\text{mat-mat}}\rangle\), with each metric normalized by the total number of chains in the corresponding system (Figs.~\ref{Fig4}b--d and S7a). The procedure for meshing the rigid NPs prior to entanglement analysis with the Z1+ algorithm is described in the SI\dag (Fig.~S6\dag). Fig.~S7b\dag reports the percentage contributions of these entanglements to the total entanglement density, \(\langle Z_{\text{Total}}\rangle\), which represents the total average number of kinks per chain.

Here, the systems are analyzed below their \(\text{T}_g\), where chain dynamics are strongly arrested, and the entanglements reported are those of the melt-equilibrated conformations retained upon quenching, so that comparisons with the melt rheology discussed below are qualitative. Although entanglements are traditionally defined as constraints stabilized by permanent crosslinks,\cite{14} they are identified here with the Z1+ algorithm as primitive-path kinks that persist when the chain ends are immobilized in space. Under this definition, two non-concatenated loops grafted to neighboring NPs can retract past one another without forming a kink, so their mutual overlap is not registered as a topological constraint. As illustrated schematically in Fig.~\ref{Fig4}a, the green linear graft and red loop on the left NP form inter-gNP entanglements with the cyan linear graft on the right NP. By contrast, the red loop also threads with the green linear graft anchored to the same particle, i.e., an intra-gNP entanglement, which does not bridge neighboring particles. Finally, the red loop on the left NP and the black loop on the right NP overlap without forming a topological constraint. Consistent with this representative picture, \(\langle Z_{\text{Total}}\rangle\) is zero for Loop-gNP at \(\lambda_{\text{loop}} = 1\) (Fig.~S7a), despite the extensive loop-loop overlap expected in the absence of matrix chains.\cite{16,19}

Loop/Linear-gNPC uniquely exhibits both Linear--Linear and Linear--Loop inter-gNP contributions (Fig.~\ref{Fig4}b), directly quantifying the inter-NP threading of linear grafts around loop grafts on neighboring NPs. However, the extent of this threading remains minimal, attributed to the high matrix volume fraction screening the grafts from extending into the coronas of neighboring NPs. The Loop--Matrix contributions in both Loop-gNPC and Loop/Linear-gNPC (Fig.~\ref{Fig4}c) directly quantify the threading of linear matrix chains around loop grafts, consistent with the smaller aggregate sizes observed by SAXS for Loop-gNPC in Fig.~S3b\dag. This is also consistent with the swelling of loop and linear grafts observed through \(R_{ee}\) and MSID characterization above, and the higher relative viscosity \(\eta_r\) of these gNPCs, as discussed below. Loop/Linear-gNPC also shows a small but non-zero Linear--Loop intra-gNP contribution (Fig.~\ref{Fig4}d), directly confirming intra-particle threading between loop and linear grafts on the same NP. Notably, Loop/Linear-gNPC achieves these contributions with only half as many linear grafts as Linear-gNPC, since both architectures are constructed at the same number of grafting sites and the same total grafted molecular weight per NP (Table~\ref{tbl:systems}), leaving fewer linear grafts available for inter- and intra-particle threading.

The interfacial mixing in these systems is further examined through the cohesive energy density (see Fig.~S8), defined as the nonbonded interaction energy of the system normalized by the volume of a single NP plus its grafts.\cite{3,5} The total cohesive energy, \(\gamma_{\text{Total}}\), and the contributions from inter-gNP cohesive energy \(\gamma_{\text{gNP-gNP}}\) (interaction between individual NPs along with their grafts), gNP-matrix interactions \(\gamma_{\text{gNP-Mat}}\), and matrix-matrix interactions \(\gamma_{\text{Mat-Mat}}\) are shown in Fig.~S8a, with the corresponding percentage contributions to \(\gamma_{\text{Total}}\) reported in Fig.~S8b\dag. All three gNPCs exhibit comparable \(\gamma_{\text{Total}}\) and comparable contributions from each interaction type, despite the pronounced differences in graft conformation and entanglement topology described above. This insensitivity is expected for chemically identical grafts and matrix chains at the same total polymer content (Table~\ref{tbl:systems}), and indicates that the differences in interfacial mixing across \(\lambda_{\text{loop}}\) are entropic in origin.\cite{9} It is also noteworthy that the nonzero \(\gamma_{\text{gNP-gNP}}\) in Loop-gNP, which exceeds that of the composites, is indicative of substantial loop-loop overlap in the absence of matrix chains.

\subsection{Connecting graft topology to melt rheology and relative viscosity}

\begin{figure}[!htb]
 \centering
 \includegraphics[width=0.9\columnwidth]{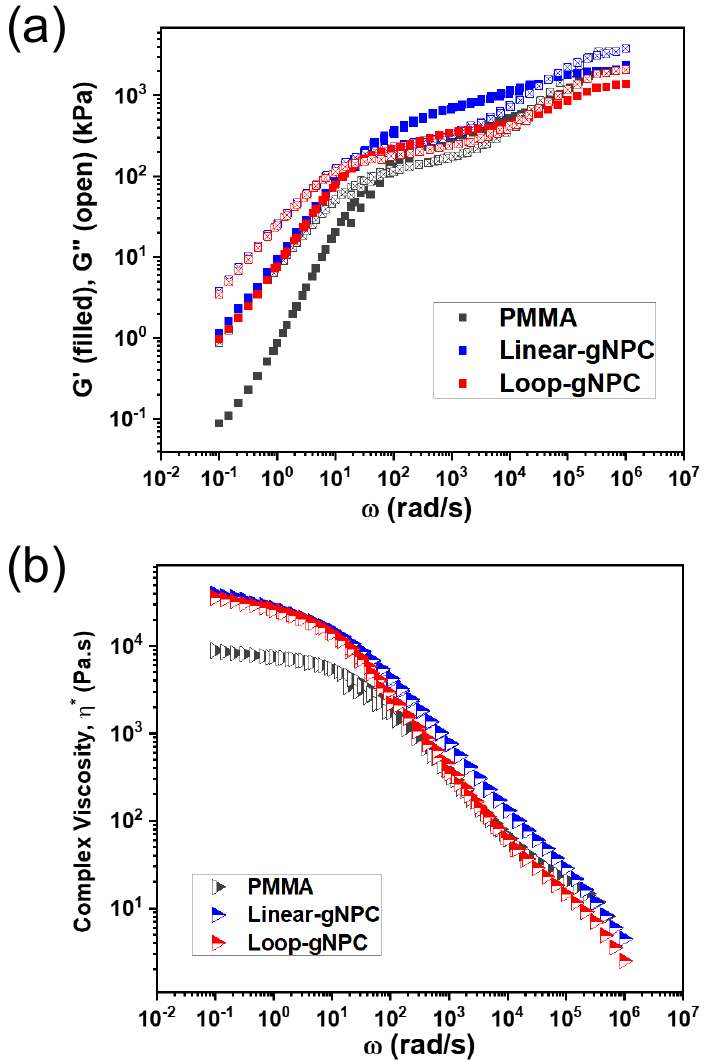}
 \caption{(a) Storage ($G'$: filled) and Loss ($G''$: open) modulus versus oscillation frequency ($\omega$) for PMMA, Linear-gNPC, and Loop-gNPC obtained in the linear viscoelastic regime, taking 473 K as the reference temperature. (b) Complex viscosity ($\eta^{*}$) versus frequency ($\omega$) for PMMA, Linear-gNPC, and Loop-gNPC obtained in the linear viscoelastic regime, taking 473 K as the reference temperature.}
 \label{Fig6}
\end{figure}

To examine interfacial mixing and viscosity, rheological measurements were performed on Linear-gNPC and Loop-gNPC samples and compared with their reference homopolymer. Small-amplitude oscillatory (SAOS) measurements were conducted on composite samples molded into 8-mm diameter disks and above their glass transition from \(413~\text{K}\) to \(473~\text{K}\), with reference temperature at \(473~\text{K}\). Master curves were constructed by horizontal shifting, and the resulting shift factors follow the Williams-Landel-Ferry (WLF) form (eqn~(S5)\dag) over the temperature range studied, as shown in Fig.~S9\dag. The fitted constants, listed in Table~S4\dag, decrease from \(C_1^0 = 14.41\) and \(C_2^0 = 293.80\) for neat PMMA to \(9.81\) and \(207.20\) for Linear-gNPC and to \(8.14\) and \(182.22\) for Loop-gNPC.
In the frequency sweep measurement (Fig.~\ref{Fig6}a), the terminal relaxation time \(\tau_{\text{t}}\) in the low-frequency region and the entanglement relaxation time \(\tau_{\text{e}}\) in the high-frequency region are obtained from the crossover of storage \(G'\) and loss \(G''\) moduli. The plateau modulus \(G_{N}\) is obtained from the minimum of \(\tan\delta\) within the rubbery region. Table~\ref{tbl:visco} summarizes the parameter values for each sample. Interestingly, the plateau modulus \(G_{N}\) for neat PMMA, Linear-gNPC, and Loop-gNPC are \(325~\text{kPa}\), \(717~\text{kPa}\), and \(292~\text{kPa}\), respectively.

The Linear-gNPC exhibits a higher storage modulus, while the Loop-gNPC exhibits unusual behavior of a network-like structure with reduced \(G_{N}\). This suggests that the linear-grafted composite maintains stronger entanglement interactions, both inter-particle graft entanglements and with the linear matrix chains, than the loop-gNPC. This observation is consistent with simulation results, which reveal that the Linear-gNPC benefits from comparable graft–matrix entanglements and a marginally higher degree of inter-gNP entanglements than its loop-grafted counterparts, as discussed above (Fig.~\ref{Fig4}a).
From the tube model,\cite{61,69} the number of entanglements per chain \(Z\) is expressed as \(Z = \left(\tau_{\text{t}} / \tau_{\text{e}} \right)^{1/3.4}\), where $\tau_{\text{t}}$, $\tau_{\text{e}}$ are the terminal and entanglement times, respectively. In linear-gNPC, penetration of the grafted chains into the linear matrix at the interface generates local density fluctuations and dynamic heterogeneity, which, in turn, facilitate mixing and promote interfacial connectivity.\cite{60} In Mbonu et al.,\cite{59} it was hypothesized—and subsequently demonstrated through current MD simulations—that linear matrix chains can thread through looped grafts, forming an interpenetrated network that enhances interfacial compatibility while simultaneously reducing the effective number of classical chain entanglements. The similarity of $G'$ and $G''$ at low frequencies indicates that both Linear- and Loop-gNPCs reach similar long-time relaxation states. However, the reduced storage and loss moduli of Loop-gNPC at high frequencies indicate faster local relaxation dynamics, a lower interfacial entanglement density, and weaker chain coupling between the grafted layers and the matrix. This behavior is a direct consequence of the loop topology, which promotes chain threading but suppresses the formation of long-lived entanglements that contribute to the high-frequency response. Fig.~\ref{Fig6}b shows the corresponding frequency dependence of the complex viscosity, $\eta^{*}$, for neat PMMA, Linear-gNPC, and Loop-gNPC. These analyses facilitate the assessment of interphase-driven differences in viscoelastic properties arising from interfacial mixing and interactions.

\begin{table}[!htbp]
 \caption{\ Linear viscoelastic data for the reference PMMA and its nanocomposites with linear and loop grafts at \(6.2\%\) NP volume fraction.}
 \label{tbl:visco}
 \small
 \begin{tabular*}{0.48\textwidth}{@{\extracolsep{\fill}}lcccc}
 \hline
 \textbf{Material} &
 \textbf{\(G_N\) (kPa)} &
 \textbf{\(\tau_{\text{t}}\) (ms)} &
 \textbf{\(\tau_{\text{e}}\) (ms)} &
 \textbf{\(Z\)} \\
 \hline
 PMMA & 325 & 14.5 & 0.045 & 5.5 \\
 Linear-gNPC & 717 & 29.3 & 0.030 & 7.5 \\
 Loop-gNPC & 292 & 38.5 & 0.058 & 6.8\\
 \hline
 \end{tabular*}
\end{table}

\begin{table*}[!htbp]
 \caption{\ Relative viscosity of simulated gNPCs from the modified Einstein equation.}
 \label{tbl:rel_visco}
 \small
 \begin{tabular*}{\textwidth}{@{\extracolsep{\fill}}>{\raggedright\arraybackslash}p{3.3cm}
 >{\centering\arraybackslash}p{2.4cm}
 >{\centering\arraybackslash}p{2.4cm}
 >{\centering\arraybackslash}p{2.6cm}
 >{\centering\arraybackslash}p{3.4cm}}
 \hline
 \textbf{Material \newline(\% $\Phi_{\text{Wt-NP}}$)} &
 \textbf{NP volume fraction ($\Phi_{\text{NP}}$)} &
 \textbf{Diameter of NP, $D$, (\AA)} &
 \textbf{Radius of gyration, $R_g$, (\AA)} &
 \textbf{Ratio of viscosity \newline($\eta_r = \eta_{\text{gNPC}} / \eta_{\text{matrix}}$)} \\
 \hline
 10 NP wt\% \\
 \hline
 Linear-gNPC & 0.0936 & 40 & $17.84 \pm 0.093$ & $6.05 \pm 0.082$ \\
 Loop-gNPC & 0.0940 & 40 & $19.15 \pm 0.533$ & $6.82 \pm 0.314$ \\
 Loop/Linear-gNPC & 0.0938 & 40 & $19.11 \pm 0.275$ & $6.79 \pm 0.164$ \\

 \hline
 \end{tabular*}
\end{table*}

The interfacial layers formed by the two grafting topologies differ markedly in chain conformation, mobility, and entanglement density, leading to distinct hydrodynamic contributions in each composite. The hydrodynamic contribution of the various grafted NPs is analyzed using the modified Einstein equation,\cite{27,28,69} given in eqn~(\ref{eqn:viscosity}).
\begin{equation}
 \eta_r = \frac{\eta_{\text{gNPC}}}{\eta_{\text{neat}}}
 = 1 + 2.5\,\phi_{NP} \left(1 + \frac{4 R_g}{D} \right)^3
 \label{eqn:viscosity}
\end{equation}

Here, \(\phi_{\text{NP}}\) is the NP volume fraction in composites, \(D\) is the NP diameter, and \(R_g\) is the radius of gyration. The normalized zero-shear viscosities for neat PMMA, Linear-gNPC, and Loop-gNPC are 1, 5.15, and 5.04, respectively. Despite their minute thermal difference, the viscosity of the Linear and Loop composites is enhanced by 5 times compared to the pure PMMA matrix zero-shear viscosity, $\eta_{\text{neat}}$. The calculated $R_{g}$ of Linear-gNPC is $74.7~\text{\AA}$ using the equation $R_{g} = b \left(\frac{M}{6 M_{\text{Kuhn}}} \right)^{1/2}$, where $b$ and $M_{\text{Kuhn}}$ are the Kuhn length and Kuhn molar mass of PMMA, with values of $15~\text{\AA}$ and $529.4~\text{g/mol}$, respectively.\cite{69} With constant particle volume fraction ($\phi_{\text{NP}} = 0.062$) and diameter ($D = 150~\text{\AA}$), the modified Einstein equation gives 5.15 for the relative viscosity, $\eta_{r}$, of Linear-gNPC, which is in excellent agreement with the experimental value.
Applying a similar analogy for Loop-gNPC and assuming the scaling law for ring polymers,\cite{11,67} $R = b N^{1/3}$, theoretical values for $R_{g}$ and $\eta_{r}$ are obtained as $66.8~\text{\AA}$ and 3.33, respectively. The Loop-gNPC exhibits a pronounced deviation from the theoretical prediction. The unexpectedly large increase in the experimentally measured viscosity is a testament to chain swelling, which warrants further investigation. This behavior likely reflects the presence of a finite fraction of linear grafts within the nominally loop-grafted population, which cannot be quantitatively resolved using experimental techniques alone. The same analysis is therefore applied to the simulated gNPCs, in which the graft composition is prescribed and the conformations are directly accessible.

CGMD simulations enable the direct resolution of grafted chains' conformations, allowing the effective size ($R_{g,eff}$) to be extracted from linear and loop topological contributions at a prescribed graft composition (\(\lambda_{\text{loop}}\)) using a weighted average of the mean-squared $R_g$ of both graft types (eqn~(\ref{eqn:effRg})).\cite{16}
\begin{equation}
 R_{g,\text{eff}} = \left[ \frac{f_{\text{L}} N_{\text{L}} \langle R_g^2 \rangle_{\text{Lin}} + f_{\text{O}} N_{\text{O}} \langle R_g^2 \rangle_{\text{Loop}}}{f_{\text{L}} N_{\text{L}} + f_{\text{O}} N_{\text{O}}} \right]^{1/2}
 \label{eqn:effRg}
\end{equation}

Here, $f_{\text{L}}$ and $f_{\text{O}}$ are the number of linear and loop grafts, and $N_{\text{L}}$ and $N_{\text{O}}$ are their respective chain lengths, as summarized in Table~\ref{tbl:systems}. For 10 NP wt\% gNPCs, the NP volume fraction and diameter are set to $\phi_{\text{NP}} = 0.094$ and $D = 40$~\text{\AA}, respectively. The final $R_{g,eff}$ values for linear grafts in Linear-gNPC and loop grafts in Loop-gNPC are $17.84$~\text{\AA} and $19.15$~\text{\AA} (Fig.~\ref{Fig2}c and Table~\ref{tbl:rel_visco}). Evaluating the effective graft size in Loop/Linear-gNPC via eqn~(\ref{eqn:effRg}) yields $19.11$~\text{\AA}. For fixed \(\phi_{\text{NP}}\) and \(D\), the viscosity ratio \(\eta_r\) scales with the cube of the hydrodynamic diameter of the grafted NP, \((D + 4 R_{g,eff})^3\). Consequently, the viscosities of Linear-gNPC, Loop-gNPC, and Loop/Linear-gNPC are 6.05, 6.82, and 6.79 times higher than that of the pure matrix, respectively (see Table~\ref{tbl:rel_visco}). The slightly higher \(\eta_r\) of Loop-gNPC (\(6.82\)) relative to Loop/Linear-gNPC (\(6.79\)) at 10 wt\% is attributed to the larger effective hydrodynamic radius of Loop-gNPC, which comprises 100\% loop grafts (\(\lambda_{\text{loop}} = 1\)), compared to Loop/Linear-gNPC that comprises a 50/50 blend of loop and linear grafts (\(\lambda_{\text{loop}} = 0.5\)). This is consistent with the above experimental conjecture that the presence of a finite fraction of linear grafts within a nominally loop-grafted population reduces \(R_{g,\text{eff}}\) and consequently \(\eta_r\). 

Despite the architectural differences between linear and loop grafts, their corresponding composites exhibit only marginal differences in their overall viscoelastic response at 10 NP wt\%. This behavior stems primarily from the formation of relatively weak interphases, a consequence of the low grafting densities and moderate molecular weights of the grafted chains in the experiments and low molecular weights in the simulations. Consistent with this interpretation, the calorimetric data discussed above show negligible differences in the glass transition temperatures of the Linear- and Loop-gNPC at 10 wt\%. With only \(\sim\)15 grafts per particle in the experimental Linear-gNPC and shorter grafts, the grafted layer exhibits insufficient crowding to enforce strong topological constraints or facilitate long-lived entanglements with the surrounding matrix chains. In the present study, the weakly entangled interfacial regions result in comparable long-time relaxation behavior and similar low-frequency moduli for both composites, as shown in Fig.~\ref{Fig6}a. The architectural differences between the grafted systems become more evident only at higher frequencies, where the loop grafts facilitate enhanced threading and mixing with the matrix. 

%%%%%%%%%%%%%%%%%%%%%%%%%%%%%%%%%%%%%%%%%%%%%%%%%%%%%%%%%%%

\section{Conclusions}

Linear- and loop-grafted PMMA-silica nanoparticles are synthesized and the interfacial structure of their composites is analyzed to understand how graft topology governs interfacial mixing. At 10 wt\% NP loading, slight changes in glass transition temperatures are observed in Linear-gNPC and Loop-gNPC systems, while SAXS reveals smaller aggregates and a lower population of larger agglomerates in the loop-grafted composite. The deviation of the measured viscosity from the predicted value in the Loop-gNPC system indicates changes in the interfacial mixing and is attributed to the unquantified fraction of residual linear grafts within the nominally loop-grafted population. The MD simulations, spanning loop graft fraction \(\lambda_{\text{loop}} = 0\), \(0.5\), and \(1\), are designed to resolve this interfacial mixing at the chain level.

It is demonstrated that the miscibility between loops and linear grafts on the same NP and between grafts and matrix is driven by increased conformational entropic mixing compared to the Linear-gNPC and Loop-gNPC systems. The non-concatenated loop grafts behave analogously to topologically constrained rings, and the motif that "rings swell in the presence of linear chains in ring/linear blends" is observed in Loop/Linear-gNPC, with the linear grafts also becoming more extended due to their topological constraint of tethering to the NP.\cite{9,10} At the same time, the curvature of the loops and their two-point anchoring introduce additional excluded-volume effects,\cite{7} which bias the loop grafts radially outward as they thread with the linear grafts. This threading is evidenced by the loop--linear inter- and intra-gNP entanglements that are unique to the blended architecture, and by its smaller entanglement length relative to Loop-gNPC. The primary driving factor for this expanded miscibility window is the loop graft fraction, which is conjectured to be below a critical "loop overlap fraction" (\(\lambda_{\text{loop}}^*\)).\cite{16,17,18,19} Above this threshold, non-concatenated loop grafts begin to form significant loop-loop overlap, i.e., mutual penetration or double folds, as observed in Loop-gNP and Loop-gNPC (\(\lambda_{\text{loop}} = 1\)). At such high \(\lambda_{\text{loop}}\), increasing topological restrictions between non-concatenated loop grafts drive them toward globule-like conformations, and consistently, Loop-gNP forms no primitive-path kinks (\(\langle Z_{\text{Total}}\rangle = 0\)) despite the extensive loop-loop overlap expected in the absence of matrix chains. 

The loop overlap fraction (\(\lambda_{\text{loop}}^*\)) is expected to depend in a nontrivial manner on loop and linear graft chain lengths, grafting density, confinement set by particle size, and whether the system is a neat graft or a composite. Quantitative determination of this threshold, \(\lambda_{\text{loop}}^*\), lies beyond the scope of the present work and will be addressed in a separate study. 
Overall, this work establishes the loop graft fraction, \(\lambda_{\text{loop}}\), as a new control parameter for tuning graft conformation and interfacial mixing in polymer-grafted nanoparticle composites, alongside grafting density and particle loading.

\section*{Author contributions}
Sri Maddukuri — Conceptualization (equal), Methodology (equal), Validation (equal), Formal analysis (equal), Investigation (lead), Writing-original draft (equal), Writing-review \& editing (lead).
Christopher Mbonu — Conceptualization (equal), Methodology (equal), Validation (equal), Formal analysis (equal), Writing-original draft (equal).
Arman Moussavi — Methodology (supporting), Validation (supporting), Formal analysis (supporting), Writing-original draft (supporting).
Pinar Akcora — Conceptualization (equal), Validation, Writing-original draft (supporting), Writing - review \& editing, Supervision (equal), Funding acquisition (equal).
Sinan Keten — Conceptualization (equal), Validation, Writing-original draft (supporting), Writing-review \& editing, Supervision (equal), Funding acquisition (equal).

\section*{Conflicts of interest}
There are no conflicts to declare.

\section*{Data availability}
The data supporting this article have been included as part of the ESI.$\dag$

\section*{Acknowledgements}
S. K., S. M., and A.M. acknowledge funding from the National Science
Foundation (award number DMR-2226081) and Army Research Office (award number W911NF2210287). The authors also acknowledge support of supercomputing grant from Quest High Performance Computing Center at Northwestern University. P. A. and C. M. thank the Stevens Provost Fellowship Funds.
This research used resources of the National Synchrotron Light Source II, a U.S. Department of Energy Office of Science User Facility, operated for the DOE Office of Science by Brookhaven National Laboratory under Contract No. DE-SC0012704.

%%%END OF MAIN TEXT%%%


%alance  % arXiv: removed, document continues into the SI
%%%REFERENCES%%%
\bibliography{references}
\bibliographystyle{rsc}

%%%%%%%%%%%%%%%%%%%%%%%%%%%%%%%%%%%%%%%%%%%%%%%%%%%%%%%%%%%%%%%%%%%%%%
%%% SUPPLEMENTARY INFORMATION (appended for the arXiv preprint)
%%%%%%%%%%%%%%%%%%%%%%%%%%%%%%%%%%%%%%%%%%%%%%%%%%%%%%%%%%%%%%%%%%%%%%
\clearpage
\onecolumn
\setcounter{figure}{0}
\setcounter{table}{0}
\setcounter{equation}{0}
\renewcommand{\thefigure}{S\arabic{figure}}
\renewcommand{\thetable}{S\arabic{table}}
\renewcommand{\theequation}{S\arabic{equation}}

\begin{center}
{\sffamily\Large\textbf{Supplementary Information}}\\[1.2ex]
{\sffamily\large\textbf{Tailoring Interfacial Properties of Polymer Grafted Nanoparticle Composites via Loop--Linear Topological Graft Blends}}\\[1.5ex]
{\sffamily Sri Maddukuri,\textit{$^{a\ddag}$} Christopher Mbonu,\textit{$^{b\ddag}$} Arman Moussavi,\textit{$^{c}$} Pinar Akcora,$^{\ast}$\textit{$^{b}$} and Sinan Keten$^{\ast}$\textit{$^{a,c}$}}
\end{center}
{\color{cream}\rule{\textwidth}{1.5pt}}
\vspace{1ex}

{\LARGE Initial Configuration for Molecular Dynamics Simulations of Loop/Linear-gNPC System}

\begin{figure}[H]
 \centering
 \includegraphics[width=250pt]{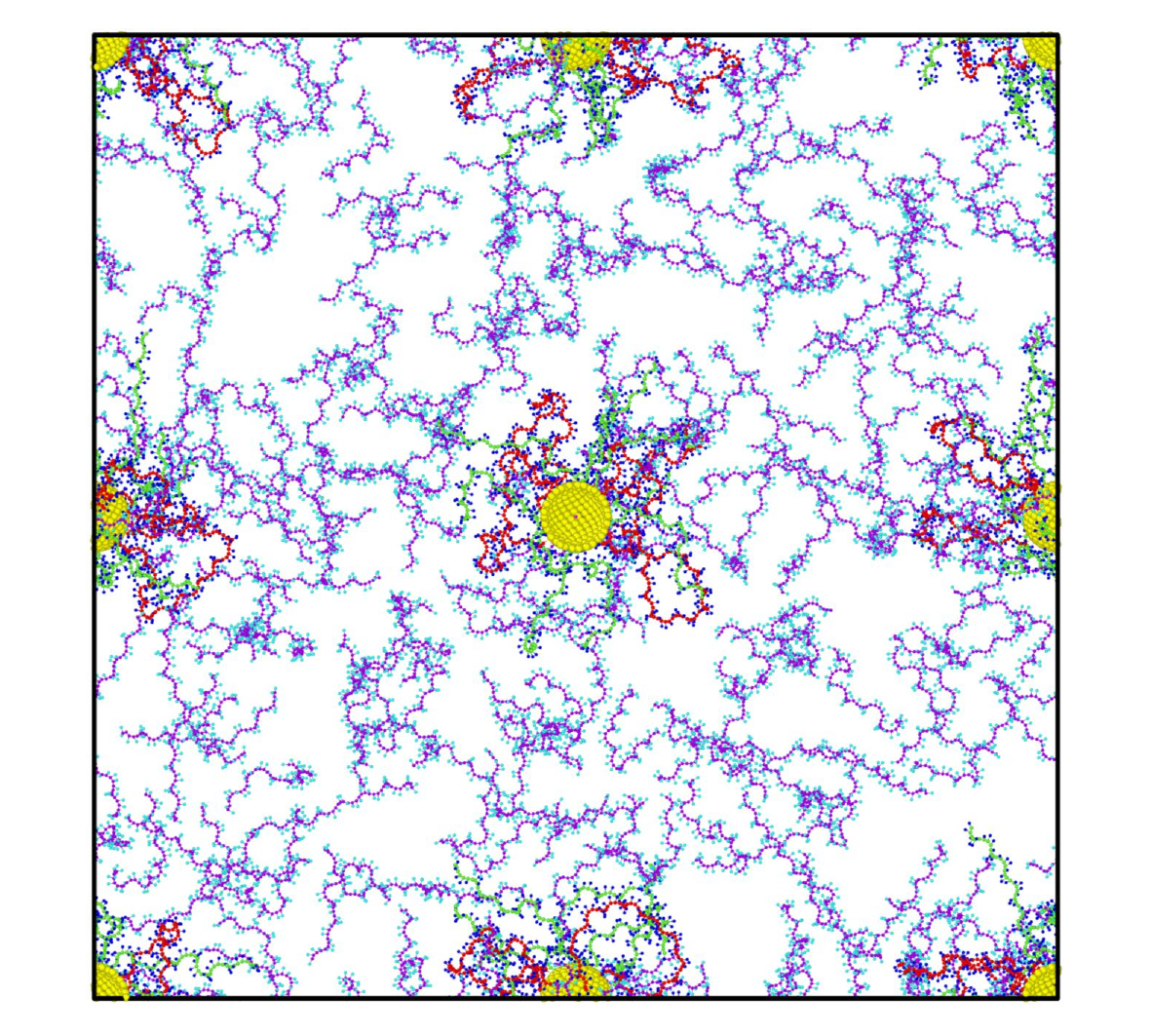}
 \caption{Starting configuration for the dilute Loop/Linear-gNPC simulated system, with loop- and linear-grafted NPs arranged on a face-centered-cubic (FCC) lattice and embedded in a matrix of free linear PMMA chains (purple) (shown in wrapped coordinates).
}
 \label{Fig:S1}
\end{figure}

\newpage
\begin{table}[H]
 \caption{\ Density and composition of simulated material systems}
 \label{Table S1}
 \small
 \begin{tabular*}{\textwidth}{@{\extracolsep{\fill}}>{\raggedright\arraybackslash}p{3.3cm}
 >{\centering\arraybackslash}p{2.15cm}
 >{\centering\arraybackslash}p{2.1cm}
 >{\centering\arraybackslash}p{2.25cm}
 >{\centering\arraybackslash}p{2.1cm}
 >{\centering\arraybackslash}p{2.2cm}}
 \hline
 \textbf{Material} &
 \textbf{Total density of the system (g/cm$^3$)} &
 \textbf{Volume fraction of NP \newline(\% $\Phi_{\text{NP}}$)} &
 \textbf{Weight fraction of NP \newline(\% $\Phi_{\text{Wt-NP}}$)} &
 \textbf{Volume fraction of graft \newline(\% $\Phi_{\text{Graft}}$)} &
 \textbf{Volume fraction of matrix \newline(\% $\Phi_{\text{Matrix}}$)} \\
 \hline
 Linear-gNP & 1.714 & 25.00 & 28.73 & 75.00 & - \\
 Linear-gNPC & 1.814 & 9.37 & 10.33 & 8.24 & 82.39 \\
 Loop-gNP & 1.726 & 25.00 & 28.73 & 75.00 & - \\
 Loop-gNPC & 1.821 & 9.40 & 10.33 & 8.24 & 82.36 \\
 Loop/Linear-gNPC & 1.817 & 9.38 & 10.33 & 8.24 & 82.38 \\
 \hline
 \end{tabular*}
\end{table}

\newpage
{\LARGE Experimental Characterization of the gNP and gNPC Samples}

\begin{figure}[H]
 \centering
 \includegraphics[width=470pt]{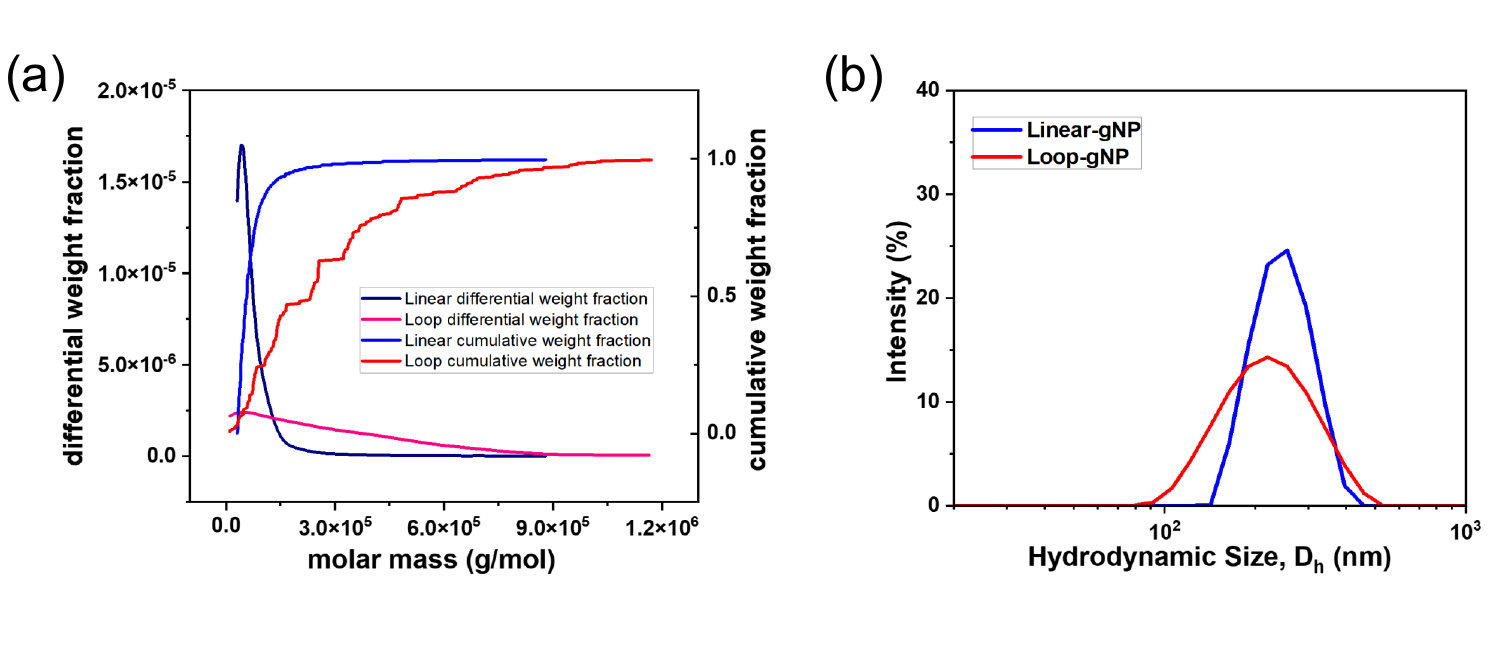}
 \caption{(a) Differential and cumulative weight fractions versus molar mass signals from the GPC/LS of the silica-etched PMMA chains before and after click reaction (for Linear-gNP and Loop-gNP); and (b) Hydrodynamic size (\(\text{D}_h\)) distribution of Linear-gNP (blue) and Loop-gNP in toluene (red).
}
 \label{Fig:S2}
\end{figure}

\newpage
{\LARGE SAXS Data Analysis}\\

Two-level Unified model fitting was used for analyzing the SAXS data. The Unified model can simultaneously account for exponential scattering and power-law scattering of arbitrary mass, surface-fractal, Porod, or diffuse-interfacial scattering. It yields accurate values for the power-law slopes and the gyration radius across multiple levels of scattering. The Unified model equation is shown as follows:\cite{71,61,69}

\begin{equation}
 I(q)=\sum_{i=1}^{n}\left[
 G_i \exp\!\left(-\frac{q^2 R_{g i}^{2}}{3}\right)
 +
 B_i \exp\!\left(-\frac{q^2 R_{g(i+1)}^{2}}{3}\right)
 \left(\frac{\operatorname{erf}\!\left(q R_{g i}/\sqrt{6}\right)^{3}}{q}\right)^{p_i}
 \right], n=2
\label{eqn:Iq}
\end{equation}

\begin{figure}[H]
 \centering
 \includegraphics[width=450pt]{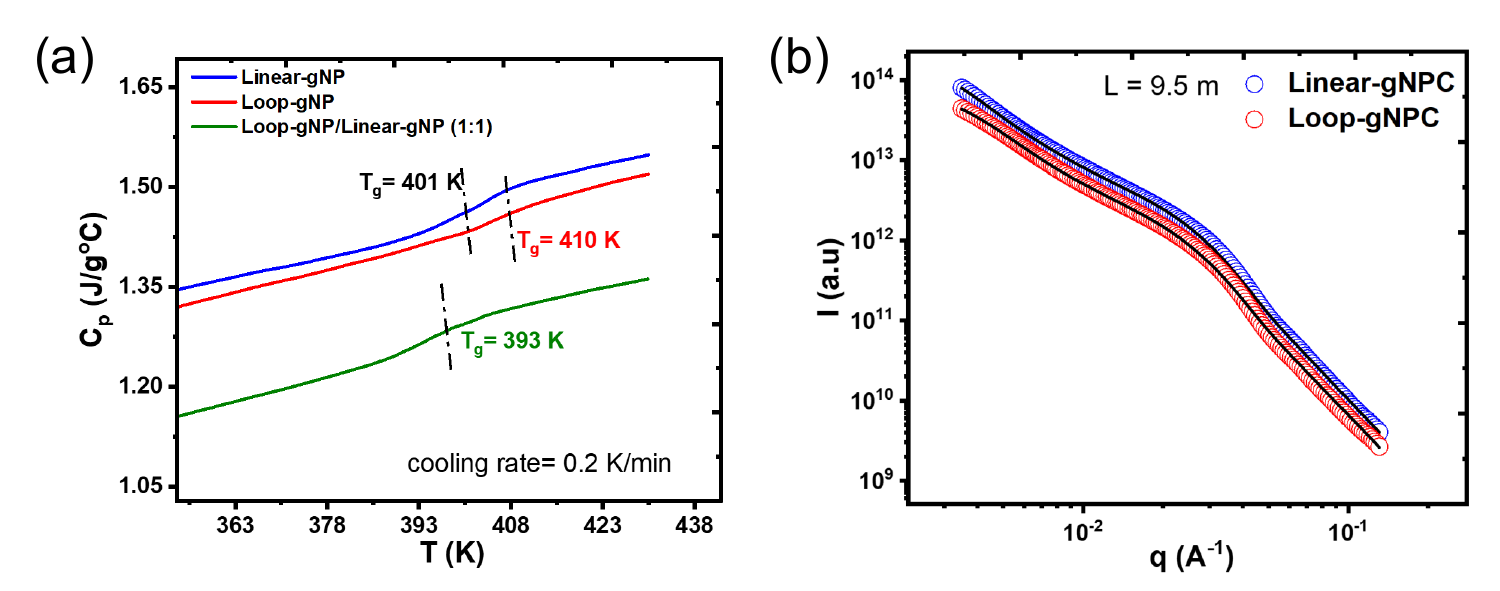}
 \caption{(a) DSC heating thermogram of Linear-gNP, Loop-gNP, and their equimolar mixture obtained at equal cooling (0.2 K/min) and heating (20 K/min); and (b) Scattering Intensity versus wave vector for Linear-gNPC and Loop-gNPC at 9.5 m sample-to-detector distance.
}
 \label{Fig:S3}
\end{figure}

In Table~S1, the fitting parameters ($p$ and $R_g$) are from the two-level Unified function for the SAXS data in Fig.~\ref{Fig:S3}b. The ratio $G_1\!:\!G_2$ indicates the relative population of the structures associated with $R_{g1}$ and $R_{g2}$. Here, $G$ is the Guinier prefactor describing the population of a structure, $B$ is the prefactor for the power-law scattering, $R_g$ is the characteristic structural size, and $p$ is the power-law exponent describing fractal morphology.

\newpage
\begin{table}[H]
 \caption{\ Intensity data fitted parameters to the two-level Unified function}
 \label{Table S2}
 \small
 \centering
 \begin{tabular*}{\textwidth}{@{\extracolsep{\fill}}>{\raggedright\arraybackslash}p{2.7cm}
 >{\centering\arraybackslash}p{2.3cm}
 >{\centering\arraybackslash}p{2.3cm}
 >{\centering\arraybackslash}p{2.3cm}
 >{\centering\arraybackslash}p{2.3cm}
 >{\centering\arraybackslash}p{2.3cm}}
 \hline
 \textbf{Material} &
 \textbf{$R_{g1}$ (\AA)} &
 \textbf{$p_1$} &
 \textbf{$R_{g2}$ (\AA)} &
 \textbf{$p_2$} &
 \textbf{$G_1$:$G_2$} \\
 \hline
 Linear-gNPC & 81.9 & 3.50 & 675.8 & 2.63 & 1:66\\
 Loop-gNPC & 82.2 & 3.44 & 536.1 & 2.60 & 1:38\\
 \hline
 \end{tabular*}
\end{table}

\newpage

\newpage
\begin{figure}[H]
 \centering
 \includegraphics[width=300pt]{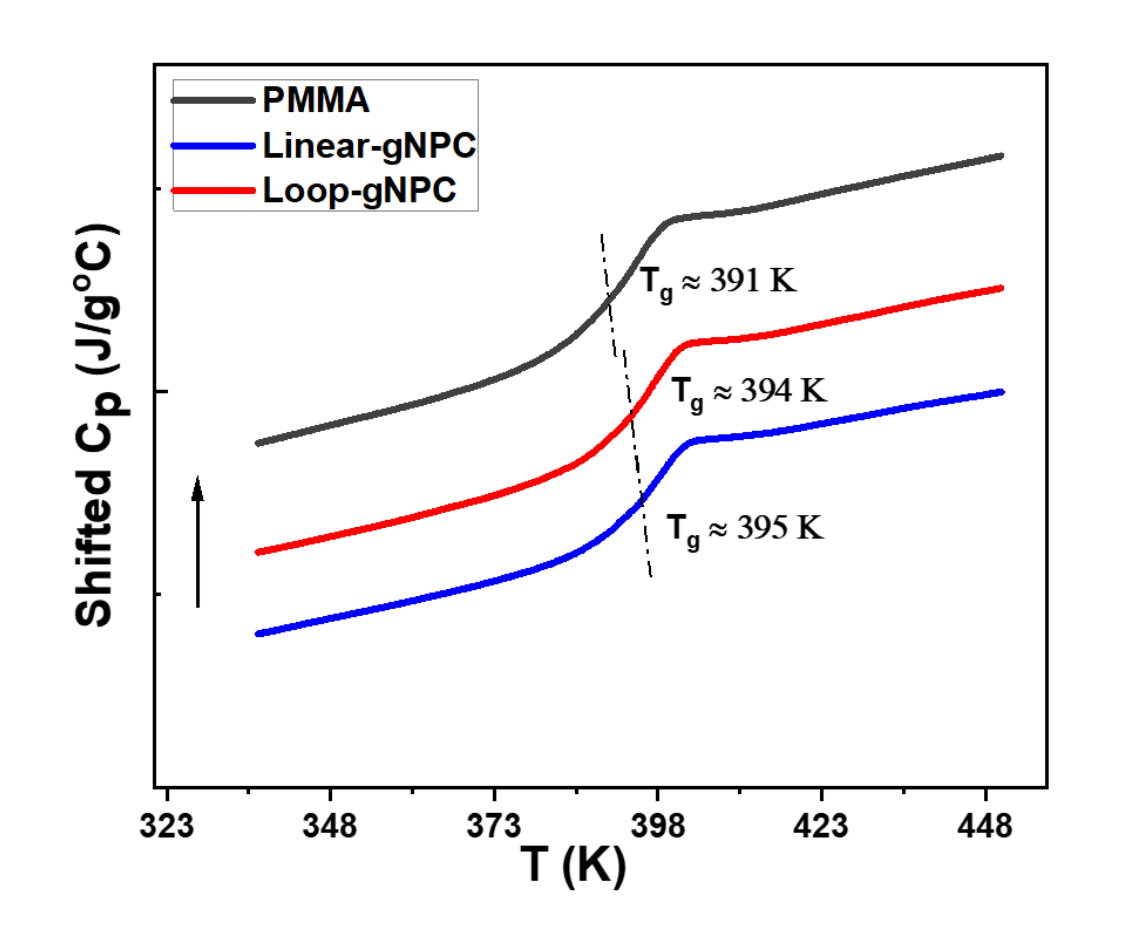}
 \caption{Experimental DSC heating thermogram of PMMA, Linear-gNPC, Loop-gNPC obtained at equal cooling and heating rate (20 K/min).
}
 \label{Fig:S4}
\end{figure}

\newpage
{\LARGE Formulation of Structural Metrics}\\

The inter-NP distance is defined as the average Euclidean separation between the centers of all six unique NP pairs in the nearly FCC lattice, using the minimum image convention. The data are pooled over the three trials. It is observed that the ideal FCC packing is slightly perturbed as particles undergo modest rearrangements, either approaching or moving apart, leading to fluctuations in inter-NP spacing driven by the packing of the topologically varied polymer blend at the interfacial region.\cite{39}
The radius of gyration, \(R_g\), quantifies the mean size and spatial extent of a chain as the root-mean-square distance of monomer positions from the chain’s center of mass (eqn~(\ref{eqn:rg}) and (\ref{eqn:com})). For all \(R_g\) calculations, only backbone beads (type A) are considered.

\begin{equation}
 R_g = \sqrt{\frac{\sum_i m_i \left\lvert \mathbf{r}_i - \mathbf{r}_{\text{COM}} \right\rvert^2}{\sum_i m_i}}
 \label{eqn:rg}
\end{equation}

\begin{equation}
 \mathbf{r}_{\text{COM}} = \frac{\sum_i m_i \mathbf{r}_i}{\sum_i m_i}
 \label{eqn:com}
\end{equation}

Where \(m_i\) denotes the mass of backbone bead \(i\), \(\mathbf{r}_i\) its unwrapped position vector, and \(\mathbf{r}_{\text{com}}\) the chain center of mass.
End-to-end distance, \(R_{ee}\), is the average straight-line distance between the terminal monomers of each chain.

The radial distance, \(R_i\), of a grafted chain is the averaged straight-line distance of monomer \(i\) (with index \(N_i\)) from its grafting site on the NP, as shown in Fig.~\ref{Fig:S6}. For loop grafts, the radial profile, \(R_i\)--\(N_i\), is obtained by computing from either of the two grafting sites.

The mean-squared internal distance (MSID) characterizes intrachain statistics as the squared Euclidean distance between two monomers of a chain separated by a contour segment of \(n\) monomers (eqn~(\ref{eqn:msid})). Equivalently, MSID is reported as \(\langle R^2(n)\rangle / n\), averaged over all intrachain segments of size \(n \in \{1, 2, 3, \ldots, N-1\}\), of the grafted polymer chains.\cite{6,7,8}

\begin{equation}
 \text{MSID} = \frac{\langle R^2(n) \rangle}{n} = \left[ \frac{1}{M} \sum_{i=1}^{M} \left[ \frac{1}{N-n} \sum_{j=1}^{N-n} |\vec{r}_j \,^i - \vec{r}_{j+n} \,^i|^2 \right] \right] \frac{1}{n}
 \label{eqn:msid}
\end{equation}

Where \(M\) is the total number of grafts analysed of a particular type, \(N\) is the degree of polymerization (Table~\ref{Table S1}), and \(\mathbf{r}^{\,i}_j\) denotes the position vector of monomer \(j\) in chain \(i\). The square root of the MSID at \(n = 1\) (see Fig.~2d) corresponds to the mean bond length, \(\langle b^2\rangle^{1/2} = 2.735~\text{\AA}\), between backbone beads in the CGMD model. Physically, MSID represents the size of intrachain segments and follows the scaling relation \(\langle R^2(n)\rangle \sim n^{2\nu}\). For open chains such as linear grafts and matrix chains, a linear scaling \(\langle R^2(n)\rangle \sim n\) is expected for sufficiently long subchains, corresponding to \(\nu = 1/2\), as they approach ideal Gaussian coil statistics; this behavior is known to be independent of the molecular weight of the linear chain.\cite{6,7,16} In contrast, the MSID for loop grafts is uniquely constrained by the ring topology. For small $n$, the internal distance grows with segment length; however, as $n$ approaches and exceeds approximately one-third of the total chain length ($N/3$), the two points defining the subchain are constrained by closure through the rest of the loop, causing their separation to decrease. This closure requirement forces the reduced MSID, $\langle R^2(n) \rangle/n$, to exhibit a characteristic maximum followed by a sharp turnover and decay at large $n$. This behavior is indicative of the more compact, globule-like conformations adopted by non-concatenated loop polymers relative to their linear counterparts.

Unless otherwise noted, all structural metrics - \(R_g\), \(R_{ee}\), radial profiles, and MSID -are ensemble averages over the corresponding populations of graft and/or matrix chains within each system and are further averaged over three independent trials initialized from distinct configurations. 
The effective graft size in eqn~(3) is instead a root-mean-square radius of gyration,\\ \(R_{g,\text{eff}} = \left[ \left( f_{\text{L}} N_{\text{L}} \langle R_g^2 \rangle_{\text{Lin}} + f_{\text{O}} N_{\text{O}} \langle R_g^2 \rangle_{\text{Loop}} \right) / \left( f_{\text{L}} N_{\text{L}} + f_{\text{O}} N_{\text{O}} \right) \right]^{1/2}\), in which the second moments are evaluated over all graft chains of the three trials taken as a single population. Because of the width of the single-chain \(R_g\) distribution, this root-mean-square value exceeds the corresponding mean over three trials by \(0.2\)--\(0.3~\text{\AA}\).

\newpage
\begin{figure}[H]
 \centering
 \includegraphics[width=250pt]{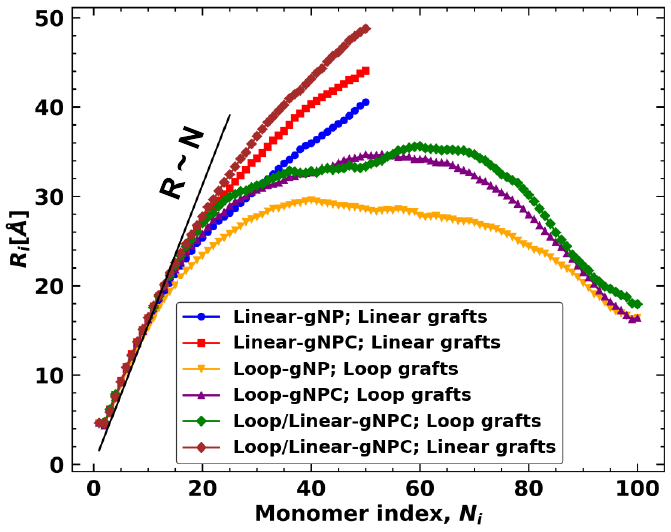}
 \caption{Radial profile of the grafted chains for the five simulated systems: the bead-wise radial position $R_{i}$ of monomer index $i$ of a graft chain measured from its grafting site on the NP surface. The solid straight line shows the linear scaling relation $R_{i} \sim N_{i}$ in the CPB regime. Here -gNP is used for the system without matrix and -gNPC for the systems with free polymer matrix.
}
 \label{Fig:S5}
\end{figure}

\newpage
{\LARGE Pre-processing Procedure for Z1+ Entanglement Analysis}\\

Fig.~\ref{Fig:S6} illustrates the meshing procedure used to mesh rigid nanoparticles (NPs) before the entanglement analysis with the Z1+ algorithm.\cite{13} Each surface bead is connected to a neighboring bead to form a dumbbell-like pair, thereby defining a confining shell that acts as a fixed rigid obstacle. This modification ensures that polymer chains are effectively excluded from penetrating the nanoparticle regions during the minimization process, thereby preserving physically realistic topological constraints. In contrast, previous studies often removed the NP (or star-polymer core). They treated individual arms or grafts as independent linear chains for entanglement analysis, which can lead to unphysical contour minimization through the NP volume.\cite{39,43} The meshing and rigid-body construction approach is derived from the supplementary code, Zmesh, provided in the Z1+ repository.\cite{13}
\\

Following implementation of the Z1+ algorithm, the normalized total number of entanglements per chain, \(\langle Z_{\text{Total}}\rangle\), is obtained by dividing the total number of entanglements by the total number of chains in the system. The entanglement length for each material (Table~\ref{Table S3}) is then determined from the modified S-kink estimate, \(N_e^{\text{MK}}\), reported in the \texttt{Z1+summary.dat} output file.\cite{5,13}
\\
\newline

{\LARGE Supporting inferences from the topology-resolved entanglement analysis}\\ 

Among the examined systems, Linear-gNP exhibits the highest fraction of interparticle entanglements, \(\sim 61\%\) \(\big(\langle Z_{\text{Inter gNP}}\rangle\big)\) (Fig.~\ref{Fig:S7}b), while the remaining \(\sim 39\%\) correspond to intra-gNP entanglements, obtained by subtracting the contributions of \(\langle Z_{\text{Inter gNP}}\rangle\), \(\langle Z_{\text{graft-mat}}\rangle\), and \(\langle Z_{\text{mat-mat}}\rangle\) from \(\langle Z_{\text{Total}}\rangle\). It is inferred that Loop/Linear-gNPC exhibits entanglement contributions that are similar to those of Linear-gNPC but with only \(\sim 2.0\%\) intra-gNP entanglements. On the other hand, as the Loop/Linear-gNPC contains a high matrix volume fraction, \(\phi_{\text{matrix}} = 0.82\), the dominant contribution to \(\langle Z_{\text{Total}}\rangle\) arises from matrix-matrix entanglements, which account for approximately \(53 \pm 3\%\), followed by graft-matrix entanglements (see Fig.~\ref{Fig:S7}b). Loop-gNPC and Loop/Linear-gNPC each exhibit \(\sim 40 \pm 2\%\) and \(\sim 41 \pm 4\%\) \(\langle Z_{\text{graft-mat}}\rangle\), respectively, arising from threading of linear matrix chains around their respective graft brushes.
\\

Recent work by Grest et al.\cite{9} on mixtures of linear and ring polymers has shown that the Flory-Huggins interaction parameter \(\chi\) is negative for ring/linear blends, with miscibility driven purely by entropic effects because the interaction energies within and between components are identical, analogous to the chemically identical loop and linear chains considered in this study. Furthermore, it has been conjectured that \(\chi\) is inversely proportional to the negative of the entanglement length, \(\chi \propto -1/N_e\), under the assumption that the entanglement lengths of the two components are nearly equal,\cite{9} which is also expected here given the short chain lengths of both linear and loop polymers. The entanglement lengths \(N_e\) of all materials, except Loop-gNP (which forms no primitive-path kinks to quantify), are listed in Table~\ref{Table S3}\dag, and are estimated from the average of three independent trials for each material. Using the values \(N_e \approx 33\) for Loop-gNPC and \(N_e \approx 30\) for Loop/Linear-gNPC, both comprising blends of short loop grafts and linear matrix, it can be inferred from the above inverse proportionality, together with the chain-conformation metrics discussed earlier, that Loop/Linear-gNPC exhibits a more negative \(\chi\) than Loop-gNPC.

\newpage
\begin{table}[H]
 \caption{\ Entanglement length (Ne) estimate for all simulated material systems.}
 \label{Table S3}
 \begin{tabular}{ll}
 \hline
 \textbf{Material} & \textbf{Entanglement length ($N_e$)} \\
 \hline
 Linear-gNP & $31.09 \pm~0.98$ \\
 Linear-gNPC & $27.48 \pm~0.70$ \\
 Loop-gNP & $-$ \\
 Loop-gNPC & $32.85 \pm~0.23$ \\
 Loop/Lin-gNPC & $30.35 \pm~0.46$ \\
 \hline
 \end{tabular}
\end{table}

\newpage
\begin{figure}[H]
 \centering
 \includegraphics[width=400pt]{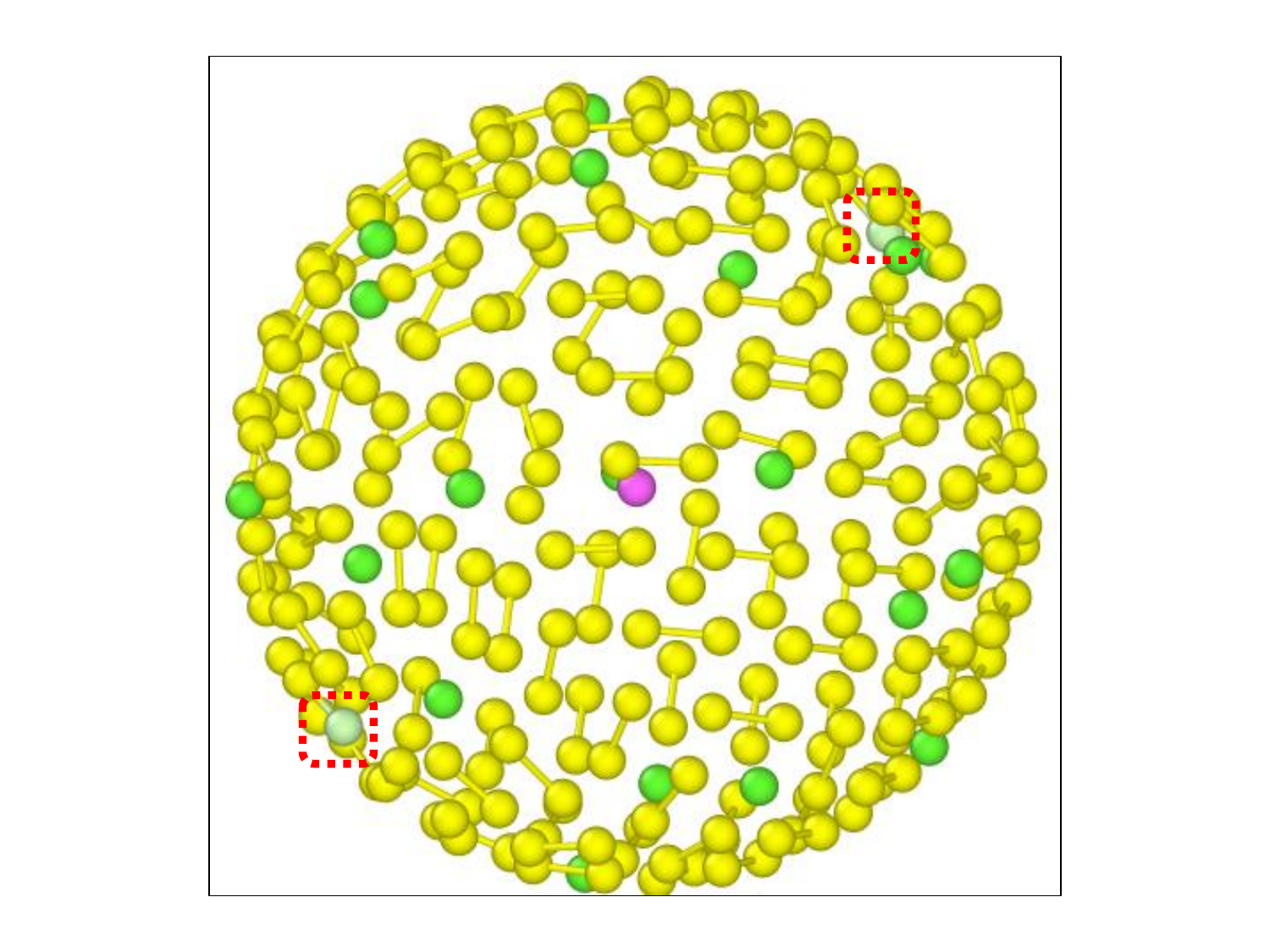}
 \caption{Meshed NP generated using a modified Zmesh algorithm for entanglement analysis. The pink bead marks the NP center, green beads denote anchoring sites of the loop and/or linear polymer-grafted chains, and yellow beads represent non-grafted NP beads. The two light-green beads (highlighted with red dotted squares) are also non-grafted beads but serve as the starting and ending reference beads for the Zmesh algorithm to construct dumbbells from all non-grafted beads.
}
 \label{Fig:S6}
\end{figure}

\newpage
\begin{figure}[H]
 \centering
 \includegraphics[width=\linewidth]{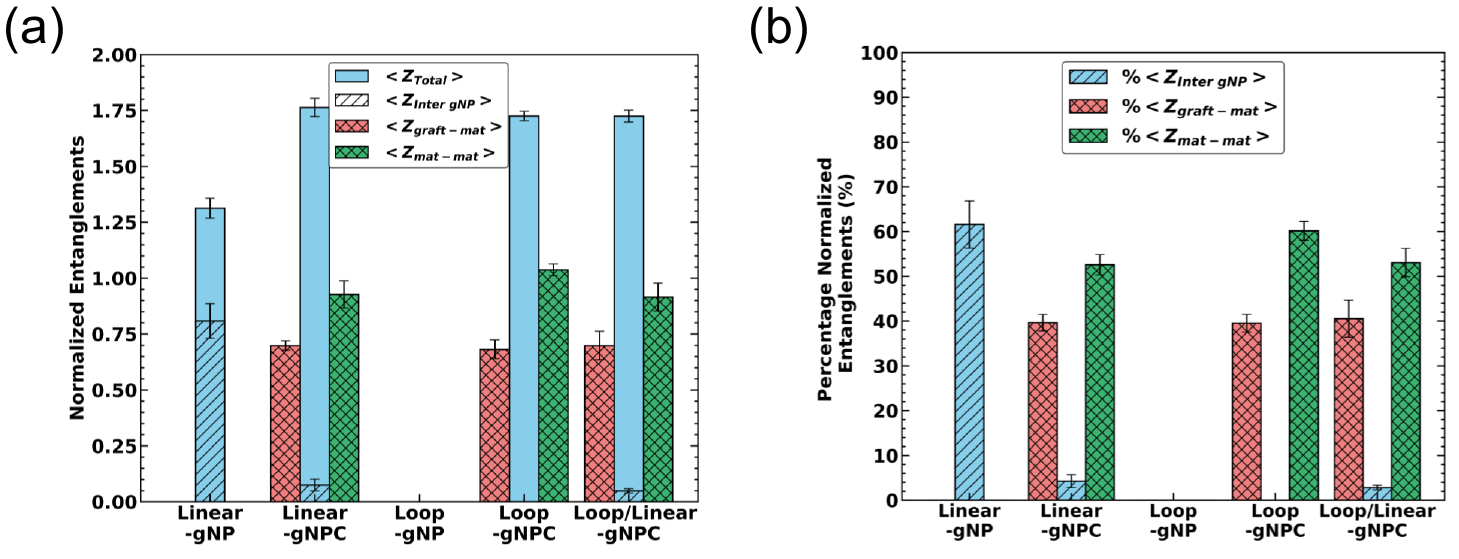}
 \caption{(a) Comparison of normalized entanglements per chain for all five simulated gNP and gNPC systems. The total normalized entanglements, $Z_{\text{Total}}$, are decomposed into: inter-gNP entanglements between grafted chains on different nanoparticles ($Z_{\text{Inter gNP}}$), entanglements between grafted chains and linear matrix chains ($Z_{\text{graft-mat}}$), and entanglements among linear matrix chains ($Z_{\text{mat-mat}}$). (b) Percentage contributions of the three interaction energy components to the total cohesive energy density, $\gamma_{\mathrm{Total}}$, for all systems. Error bars indicate standard deviations over three independent simulations.
}
 \label{Fig:S7}
\end{figure}

\newpage
\begin{figure}[H]
 \centering
 \includegraphics[width=\linewidth]{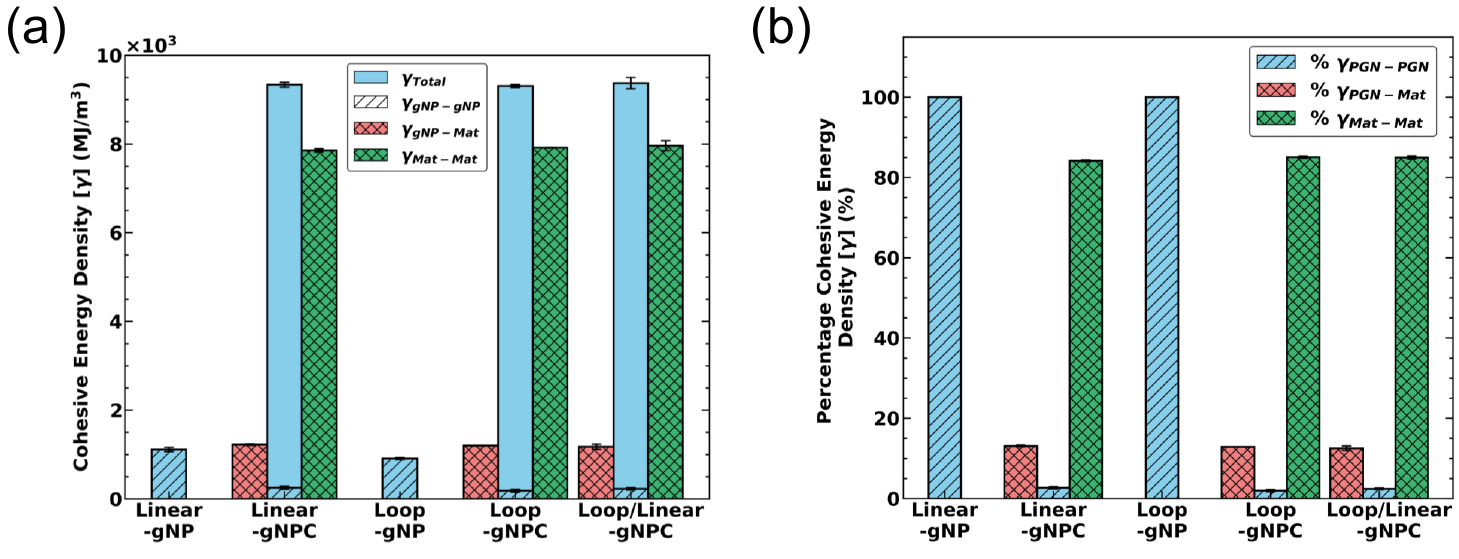}
 \caption{(b) Cohesive energy density ($\gamma$) normalized by the gNP volume (NP + grafted chains), with contributions from non-bonded interaction energy between gNPs ($\gamma_{\mathrm{Inter\text{-}gNP}}$), gNP--matrix chain interactions ($\gamma_{\mathrm{gNP\text{-}mat}}$), and interactions among matrix chains ($\gamma_{\mathrm{mat\text{-}mat}}$) towards the total cohesive energy density, $\gamma_{\mathrm{Total}}$. (b) Percentage contributions of all three entanglement types to $Z_{\mathrm{total}}$ for all systems. (b) Percentage contributions of the three interaction energy components to the total cohesive energy density, $\gamma_{\mathrm{Total}}$, for all systems. Error bars indicate standard deviations over three independent simulations.
}
 \label{Fig:S8}
\end{figure}

\newpage
The time-temperature superposition (TTS) allows rheological data at different temperatures to be combined into a master curve by shifting them horizontally on a log scale. It is described by the Williams-Landel-Ferry (WLF) shifting factor, given by the equation:\cite{61,62,69}

\begin{equation}
\log(a_T) = \frac{-C_1^0\,(T - T_0)}{C_2^0 + (T - T_0)}
\label{eqn:WLF}
\end{equation}

where $a_T$ is the shift factor and $T_0$ is the reference temperature, and $C_1^0$, $C_2^0$ are material-specific constants.

\begin{figure}[H]
 \centering
 \includegraphics[width=300pt]{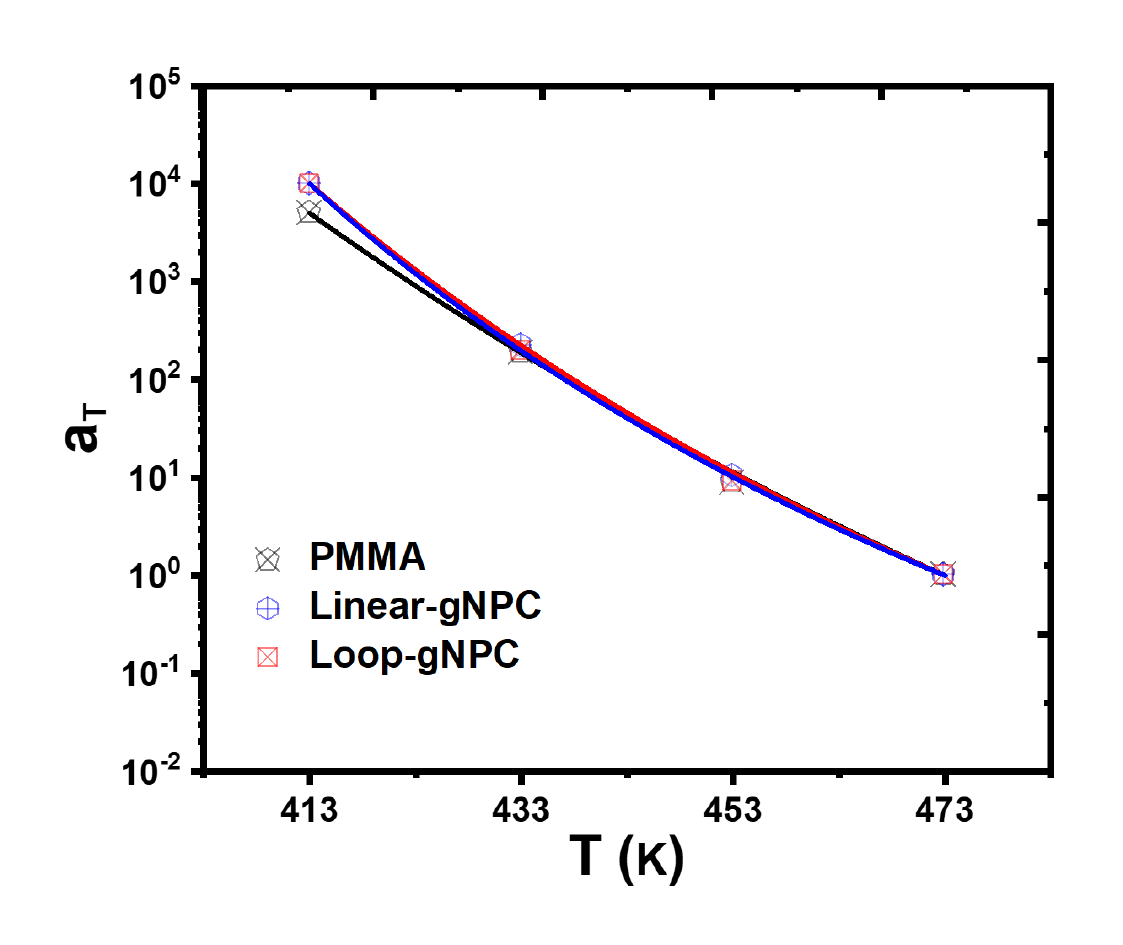}
 \caption{WLF shift factor versus temperature at 473 K reference point.}
 \label{Fig:S9}
\end{figure}

\newpage
\begin{table}[H]
 \caption{\ Material constants obtained from the shift factor plot presented in Fig.~\ref{Fig:S9}}
 \label{Table S4}
 \begin{tabular}{lll}
 \hline
 \textbf{Material} &
 \textbf{$C_{1}^0$} &
 \textbf{$C_2^0$} \\
 \hline
 PMMA & 14.41 & 293.80 \\
 Linear-gNPC & 9.81 & 207.20 \\
 Loop-gNPC & 8.14 & 182.22\\
 \hline
 \end{tabular}
\end{table}

\newpage

\end{document}